\documentclass[preprint,languages,breakmath]{seismica}

\usepackage{bm}
\usepackage{placeins}
\renewcommand*{\doi}[1]{\href{https://doi.org/#1}{doi:~\nolinkurl{#1}}}

\title{Surface-Wave Dispersion and Sensitivities in Vertically Transversely Isotropic Media Using Richardson Extrapolation and Automatic Differentiation}

\author[1]{Kiwamu Nishida
	\href{https://orcid.org/0000-0001-6778-8080}{ORCID 0000-0001-6778-8080}
	\thanks{Corresponding author: knishida@eri.u-tokyo.ac.jp}
}
\affil[1]{Earthquake Research Institute, the University of Tokyo}

\begin{document}

\maketitle

\renewcommand{\abstractname}{Abstract}
\begin{abstract}
We develop a method for calculating Love- and Rayleigh-wave dispersion and sensitivities in horizontally layered, vertically transversely isotropic media with smooth gradients and discontinuities. 
We combine analytical Haskell/minor-matrix propagation with Richardson extrapolation. For isolated, simple trapped modes with positive group velocity, signed zero crossings give the phase-velocity order of the roots at fixed frequency.
\texttt{Disper26} runs faster than \texttt{DISPER80} on a shared layer-cake model and reaches common phase-velocity error targets faster on continuous VTI profiles.
Along smooth branches with simple roots, first-order automatic differentiation gives sensitivities of signed Rayleigh-wave ellipticity. Applied to variational phase-velocity kernels, it also yields group-velocity sensitivities and phase-velocity Hessians. 
First-order kernel corrections evaluated at the nongravitating solution account for background gravity in both fluid and solid regions without directly solving the gravity-dependent wave equations. In a model based on the Preliminary Reference Earth Model with a 3-km ocean, background gravity in the ocean reduces Rayleigh-wave phase velocity by about 0.3\% near 7\,s. 
With fixed interfaces, Hessian-based Taylor surrogates meet the phase-velocity prediction targets at larger sampled amplitudes of shallow shear-velocity perturbations than first-order approximations do. Once constructed at a reference model, they predict phase velocities faster than direct calculations.
\end{abstract}

\section*{Non-technical summary}
Seismic surface waves travel at speeds that depend on their period and on the structure beneath them. Comparing observed and predicted speeds helps reveal how Earth's properties vary with depth, but this requires many repeated calculations. We combine analytical solutions for thin layers with an extrapolation procedure that improves accuracy for smoothly varying structures. A mode-counting procedure helps identify the wave branch being calculated. Automatic differentiation supplies sensitivities to the structural parameters, which we use to construct a local approximation for rapid predictions near a reference model. Tests show that this approximation can greatly reduce the cost of repeated calculations within the investigated range of structural changes. Using the local Taylor approximation to infer Earth structure from observations would require checking its accuracy over the range of models explored in the inversion. We also examine gravity effects on surface-wave speeds in a model with a 3-km ocean. The water layer and the solid Earth both contribute to this effect, at different periods. A first-order correction brings the flat-Earth results closer to spherical calculations.

\section{Introduction}

Surface-wave dispersion constrains shear-wave velocity structure in sediments, the crust, and the upper mantle. For some oceanic paths, a single isotropic upper-mantle model cannot simultaneously fit the observed Love- and Rayleigh-wave dispersion. Such discrepancies motivate the use of vertically transversely isotropic (VTI) models to infer radial anisotropy, including in the upper-mantle low-velocity zone \citep{Aki1963-zw,AndersonRegan1983}.
Numerical methods for calculating surface-wave dispersion in layered VTI media are well established \citep[e.g.,][]{Takeuchi1972-hk}.
 Inversion calls for repeated evaluation of these curves and, in derivative-based methods, their sensitivities, making the cost of achieving a specified accuracy important.

We focus on shooting methods, which propagate a solution satisfying the lower boundary condition and search for roots of a surface boundary condition. Two standard implementations are analytical propagation through each layer, as in Haskell-matrix methods, and direct numerical integration of the depth-dependent ordinary differential equations. Although classical, these shooting methods offer practical advantages for computing dispersion curves of the fundamental mode and selected higher modes.

In the Thomson--Haskell matrix method \citep{Haskell1953-wc}, propagation through a layer-cake model---a stack of horizontal homogeneous layers underlain by a homogeneous half-space---is evaluated by multiplying analytical layer matrices rather than numerically integrating the differential equations within each layer, providing an efficient basis for repeated forward calculations.
The original matrix product can become unstable when evanescent terms grow rapidly; minor-matrix \citep{Woodhouse1988-oi}, compound-matrix \citep{Takeuchi1972-hk}, and reduced-delta-matrix \citep{Dunkin1965-xl} formulations address this problem while preserving the closed-form layer solutions.

In the minor-matrix formulation, the eigenfunction is a linear combination of independent solutions that satisfy the lower boundary condition. Eliminating the unknown coefficients of this linear combination from the surface boundary conditions naturally leads to determinants formed from pairs of solution components, i.e., minors. These minors themselves satisfy a closed system of differential equations and can therefore be propagated directly.

Applications of analytical matrix methods to VTI dispersion have developed through a more limited set of specialized formulations.
\citet{Anderson1961-px} extended the propagator approach to transversely isotropic layers, and \citet{Ikeda2013-hc} formulated a reduced-delta-matrix method for VTI Rayleigh waves. 
Stable alternatives based on generalized reflection and transmission matrices have also been developed \citep{Chen1993-sz,Pan2025-lz,Yuan2024-hw}, although their computational cost can be higher than that of minor-matrix methods for calculating surface-wave dispersion.
Here we build on the analytical minor-matrix formulation for VTI media and consider how its efficiency can be retained for VTI models with continuously varying material properties.

The standard Haskell formulation assumes piecewise-constant material properties. Resolving the effect of smooth gradients on dispersion by layer subdivision alone can therefore require many thin layers and substantial computational effort.
Direct numerical integration, commonly using Runge--Kutta methods, accommodates continuously varying coefficients \citep{Takeuchi1972-hk,Saito1988-po, Woodhouse1988-oi,Mineos-software}. 
At a fixed integration order, achieving higher accuracy generally requires smaller depth steps, increasing both the step count and the computational cost.
To extend analytical propagation to smoothly varying structures, we combine the VTI Haskell matrix with Richardson extrapolation---the principle underlying Romberg integration---applied to a sequence of midpoint layer approximations.
At every refinement level, material discontinuities remain at layer boundaries, and we subdivide only the smooth intervals between them.
The resulting method combines the speed of analytical propagation with a flexible representation of continuous gradients and material interfaces.

Reliable dispersion calculations also require correct identification of the mode branch.
When roots are closely spaced, as can occur in models with low-velocity zones, a root search may miss a root or select one from the wrong mode branch. 
In global seismology, \citet{Woodhouse1988-oi} introduced a mode-counting method for spherically stratified Earth models \citep[see also][]{Woodhouse2015-yq}.
Adapting this principle to our Haskell/minor-matrix shooting method, we relate Woodhouse's mode count to the signed zero crossings used in \texttt{Mineos} and specify how to initialize the count from the decaying half-space solution and evaluate crossings at layer interfaces and the free surface.
These details determine the Love- or Rayleigh-wave root order used in subsequent calculations.

Surface-wave sensitivities have traditionally been obtained from variational kernels expressed in terms of eigenfunctions \citep{Takeuchi1972-hk,Saito1988-po}. An alternative is to differentiate the layer matrices and their recursions explicitly \citep{Urban1993-xq,Saito2006,Cercato2007-nd}. 
These earlier methods already propagate derivatives using the chain rule, in a form that can be viewed as a manually derived counterpart of forward-mode automatic differentiation (AD). 
Modern AD automates this process and makes it easier to change the parameterization or observable without deriving and implementing a new set of derivative expressions. 
Recent surface-wave inversion methods also demonstrate the practical use of modern AD \citep{Liu2024-on}.

In this study, we combine analytical VTI propagation, Richardson extrapolation, and AD in \texttt{Disper26} to compute dispersion curves for models containing both continuous gradients and discontinuities. 
Richardson extrapolation retains the closed-form Haskell matrices at every refinement level; AD then differentiates this analytical propagation and the associated variational expressions. 
We use AD to calculate group velocity and the sensitivities of group velocity and Rayleigh-wave ellipticity. Differentiating variational phase-velocity kernels with AD also yields group-velocity kernels and phase-velocity Hessians.
The Hessians support local second-order Taylor surrogates, whose accuracy and evaluation cost we assess over a specified range of model perturbations.
\texttt{Disper26} can also account for physical dispersion by adjusting the elastic moduli from a reference period to the target period using bulk and shear quality factors.

Section~\ref{sec:matrix-framework} reviews the minor-matrix formulation and evaluates gravitational corrections, followed by mode counting for root selection in Section~\ref{sec:mode-counting}.
Section~\ref{sec:romberg} develops the extrapolation procedure, and Section~\ref{sec:prem-cmp} compares the runtimes of \texttt{Disper26} and \texttt{DISPER80} for a shared layer-cake model and for continuous VTI profiles at matched phase-velocity error targets.
Finally, Section~\ref{sec:ad} formulates the AD calculations, which Section~\ref{sec:plan-l} applies to local surrogate modeling to assess accuracy and computational cost.

\section{A minor-matrix formulation for seismic-wave propagation in VTI structures}
\label{sec:matrix-framework}

The minor-matrix formulation for seismic-wave propagation in VTI structures has been developed in several studies \citep[e.g.,][]{Takeuchi1972-hk,Saito1988-po,Ikeda2013-hc}.
\citet{Ikeda2013-hc} give the Haskell and reduced delta matrices for Rayleigh waves in VTI media.
This section summarizes the formulation as a basis for the extensions developed below.

During method development, the author used GPT5.6SOL, GPT6Astra, GPT6.2Astra, Opus 5.5, and Fable 5.2 to assist with mathematical derivations, the design of verification procedures, and debugging the research code. The author verified the derivations, numerical results, and software.

\subsection{SH-wave formulation (Love waves)}

We use an upward-positive vertical coordinate $z$, with the free surface at $z=0$ and the lower half-space extending to $z\to-\infty$.
The numerical implementation stores positive downward depth $d=-z$; this coordinate conversion does not redefine the stress amplitudes below.
The finite layers are numbered $n=1,\ldots,N$ upward from the lower half-space, which is assigned index 0. Layer $n$ extends from $z_{n-1}$ to $z_n$, with $h_n=z_n-z_{n-1}>0$ and $z_N=0$.
Layer labels appear as subscripts on complete matrices and state vectors, whereas state-component indices appear as subscripts on their scalar entries.
In VTI media, SH motion (Love waves) is decoupled from P-SV motion. The state vector $\bm{y} = [y_1(z), y_2(z)]^T$ is defined by out-of-plane displacement $u_y$ and shear stress $\sigma_{yz}$ as $u_y = -i y_1(z) e^{i(kx-\omega t)}$ and $\sigma_{yz} = -i y_2(z) e^{i(kx-\omega t)}$, where the subscripts $x$ and $y$ denote the components, $t$ is time, $\omega$ is angular frequency, and $k$ is horizontal wavenumber.
The subscript $y$ denotes the spatial component, whereas boldface $\bm{y}$ denotes the state vector hereafter.

The SH problem is specified by the density $\rho$ and the elastic moduli $c_{44}$ and $c_{66}$ (for isotropic media, $c_{44} = c_{66} =\rho \beta^2$).

\subsubsection{Vertical wavenumber}

The vertical wavenumber $\nu$ is derived from the equation of motion:
\begin{equation}
c_{44} \frac{\mathrm{d}^2 y_1}{\mathrm{d}z^2} + (\rho \omega^2 - c_{66} k^2) y_1 = 0.
\end{equation}
Defining $\nu$ such that $y_1 \propto \exp(\pm \nu z)$:
\begin{equation}
\nu^2 = \frac{c_{66} k^2 - \rho \omega^2}{c_{44}}.
\end{equation}
We take $\nu$ as the complex square root. For waves propagating in a layer, $\nu$ is imaginary. For the decaying solution in the half-space, $\nu$ is real and positive, so that the displacement vanishes as $z\to-\infty$.

\subsubsection{Layer matrix elements (\texorpdfstring{$2\times 2$}{2 by 2})}

The layer matrix $\bm{A}$ relates the state vectors at the two layer boundaries:
\begin{equation}
\bm{y}_n(z_n) = \bm{A}_n(h_n)\bm{y}_n(z_{n-1}),
\end{equation}
where the Haskell propagator matrix \citep{Haskell1953-wc} for SH waves is
\begin{equation}
\bm{A}_n(h_n) = \begin{pmatrix}
\cosh(\nu h_n) & \frac{1}{\zeta} \sinh(\nu h_n) \\
\zeta \sinh(\nu h_n) & \cosh(\nu h_n)
\end{pmatrix}.
\end{equation}
Here $\zeta=c_{44}\nu$ is the SH impedance and $y_2=c_{44}\,\mathrm{d}y_1/\mathrm{d}z$. The material properties and derived quantities $\nu$ and $\zeta$ refer to layer $n$; their layer labels are suppressed within this single-layer expression.

The factor $\sinh(\nu h_n)/\nu$ has a removable singularity when $\nu\to0$, corresponding here to the horizontal SH-wave speed $c=\sqrt{c_{66}/\rho}=\beta_H$.
Following the regular treatment of $\sinh x/x$ discussed by \citet{Saito1978}, we evaluate it as $h_n\,\operatorname{sinhc}(\nu h_n)$,
with $\operatorname{sinhc}(0)=1$. The finite-layer matrix and its derivatives then remain regular at this velocity. 
The same analytical function applies to real and imaginary arguments, so separate derivative formulas for propagating and evanescent waves are unnecessary.
Supplementary Section~S4 gives the limiting expressions and their use in AD.

\subsubsection{Boundary values}

In the lower half-space, the decaying solution is
$y_1\propto\exp(\nu z)$ for $\operatorname{Re}(\nu)>0$.
The corresponding stress is $y_2=\zeta y_1$, so the initial state at
the bottom interface is $\bm{y}_0(z_0)\propto[1,\zeta]^T$, with $\zeta$ evaluated in the half-space.
The free-surface condition is $y_2(z_N)=y_2(0)=0$.

\subsection{P-SV-wave formulation (Rayleigh waves)}
\label{subsec:psv}

Only a brief overview of the VTI P-SV minor-matrix (reduced-delta-matrix) formulation of \citet{Ikeda2013-hc} is given here; further details are available in that study.
A fluid layer can also be included following \citet{Saito1988-po}.

\subsubsection{Solid layer}
For P-SV waves (Rayleigh waves), the state vector $\bm{y} = [y_1(z), y_2(z), y_3(z), y_4(z)]^T$ 
is defined by the in-plane displacement and stress components as
$u_z = y_1(z) e^{i(kx-\omega t)}$, $\sigma_{zz}=y_2(z)e^{i(kx-\omega t)}$, $u_x = iy_3(z) e^{i(kx-\omega t)}$, and $\sigma_{zx} = iy_4(z) e^{i(kx-\omega t)}$ following \citet{Ikeda2013-hc}.

The parameters of the P-SV problem are the density $\rho$, elastic moduli $c_{11}, c_{13}, c_{33}, c_{44}$ (for isotropic media: $c_{11} = c_{33} = \rho \alpha^2$, $c_{44} = \rho\beta^2$, $c_{13} = c_{33} - 2c_{44}$), angular frequency $\omega$, and horizontal wavenumber $k$.
We also use the equivalent stiffness notation $A=c_{11}$, $C=c_{33}$, $F=c_{13}$, $L=c_{44}$, and $N=c_{66}$; the corresponding wave-speed and anisotropy parameterization ($\alpha_H$, $\alpha_V$, $\beta_H$, $\beta_V$, $\eta$, and $\rho$) is defined in Supplementary Section~S3.

The minor-matrix formulation, which improves numerical stability for deep layered models, is built from the propagator matrix $\bm{A}$ for the state vector:
\begin{equation}
\bm{y}_n(z_n) = \bm{A}_n(h_n) \bm{y}_n(z_{n-1}),
\end{equation}
where $[\bm{A}_n]_{ij}$ are the elements of the $4\times 4$ Haskell propagator matrix, with $i,j$ labeling state components \citep{Haskell1953-wc,Ikeda2013-hc}.
For a stack of $N$ solid layers, the solution at the free surface, $z=z_N=0$, can be expressed as
\begin{equation}
    \bm{y}_N(z_N) = \bm{A}_N(h_N)\bm{A}_{N-1}(h_{N-1})\cdots
    \bm{A}_1(h_1)\bm{y}_0(z_0).
\end{equation}

For two independent solutions $\bm{y}^{(1)}$ and $\bm{y}^{(2)}$ decaying in the lower half-space, define the second-order minors $Y_{ij}=y_i^{(1)}y_j^{(2)}-y_i^{(2)}y_j^{(1)}$. Their propagation through layer $n$ is
\begin{equation}
 Y_{ij}(z_n)=\sum_{1\le r<s\le4}b^{[n]}_{ijrs}(h_n)Y_{rs}(z_{n-1}),
\end{equation}
where
\begin{equation}
 b^{[n]}_{ijrs}(h_n)
 =[\bm{A}_n(h_n)]_{ir}[\bm{A}_n(h_n)]_{js}
 -[\bm{A}_n(h_n)]_{is}[\bm{A}_n(h_n)]_{jr}.
\end{equation}
Square-bracketed superscripts identify layer-specific scalar quantities, including propagator entries and material parameters, whereas parenthesized superscripts label independent solutions.

The bilinear displacement--traction invariant vanishes for these two decaying solutions. 
In the stated component order, this gives $Y_{12}+Y_{34}=0$ \citep{Takeuchi1972-hk}, leaving five independent minors. 
The reduced state vector within layer $n$ is
\begin{equation}
    \bm{Y}_n(z) \equiv [Y_{12}(z), Y_{13}(z), Y_{14}(z), Y_{23}(z), Y_{24}(z)]^T.
\end{equation}
The minor propagation can then be represented by the $5\times 5$ matrix $\bm{b}_n$.

\subsubsection{Liquid layer with the Cowling approximation}
\label{subsec:fluid-cowling}

In a liquid layer, the solid four-component state is replaced by $\bm{y}_f=[y_{f,1},y_{f,2}]^T$, defined by
$u_z=y_{f,1}(z)e^{i(kx-\omega t)}$ and $\sigma_{zz}=y_{f,2}(z)e^{i(kx-\omega t)}$.
Here $\sigma_{zz}$ is the Lagrangian normal-stress perturbation (minus the Lagrangian pressure perturbation).
Let $z_{\mathrm{sf}}$ denote the seafloor position. With zero shear traction there, the solid-to-fluid state can be chosen, up to a common normalization, as $y_{f,1}(z_{\mathrm{sf}})=Y_{14}(z_{\mathrm{sf}})$ and $y_{f,2}(z_{\mathrm{sf}})=Y_{24}(z_{\mathrm{sf}})$ \citep{Saito1988-po}.
When the background gravity is zero, $\sigma_{zz}$ reduces to the normal-stress perturbation used to define the solid state.

Under the Cowling approximation, retaining the background gravity but neglecting perturbations of the gravitational potential, the Haskell propagator is given in Supplementary Section~S1. This propagator serves only to check phase velocities in Section~\ref{subsec:gravity-effects}; energy integrals, group velocities, and the AD sensitivities and phase-velocity Hessians (Section~\ref{sec:ad}) are all evaluated in the nongravitating model.
For a solid VTI medium, the Haskell matrix is already algebraically complicated, and extending it to include background gravity under the Cowling approximation, although possible in principle, offers little practical advantage. We evaluate the effects of background gravity in both the fluid and
the solid to first order in $g$ using the kernel $K_g$
(Section~\ref{subsec:gravity-effects}).

\subsection{Earth-flattening transformation}
\label{subsec:eft}

\begin{figure*}
    \centering
    \includegraphics[width=\linewidth]{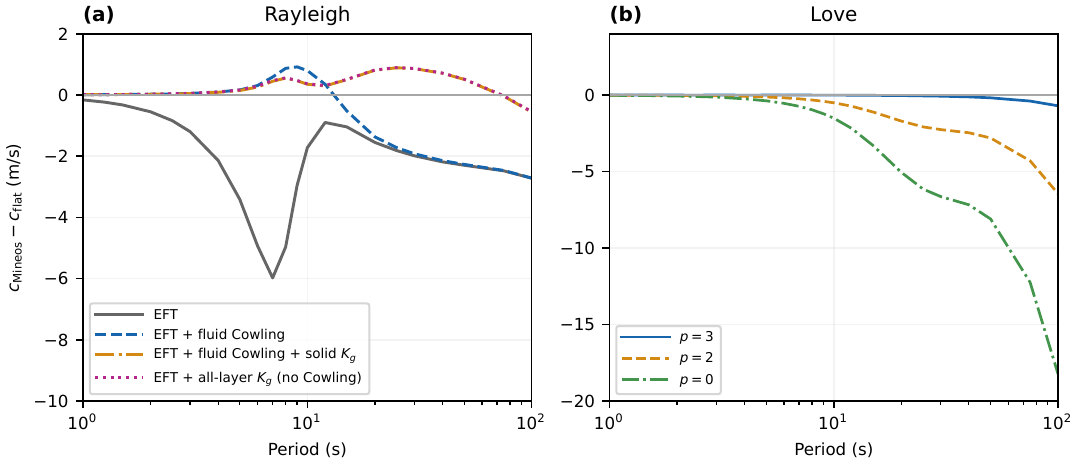}
    \caption{Phase-velocity residuals $\delta c \equiv c_{\mathrm{Mineos}} -c_{\mathrm{flat}}$ for the reference model with a 3-km ocean, where $c_{\mathrm{Mineos}}=\omega R_E/(\ell+1/2)$. (a) Rayleigh-wave results using (i) EFT, (ii) EFT with the fluid-layer Cowling correction, (iii) EFT with both the fluid Cowling correction and the solid $K_g$ correction, and (iv) EFT with $K_g$ corrections over both fluid and solid regions, without Cowling propagation. Kernel corrections are added to the flat-model velocity with their computed signs. The last two curves nearly coincide; their maximum difference at the sampled periods is 0.027\,m/s. The solid $K_g$ term in (iii) is evaluated at the nongravitating reference model. (b) Love-wave results using EFT with $p=0$, $p=2$, and $p=3$. In both panels, the horizontal axis shows the nominal target periods, each paired with the nearest discrete \texttt{Mineos} eigenperiod.}
    \label{fig:EFT}
\end{figure*}

The Earth-flattening transformation (EFT) maps spherical elastic moduli
and density (subscript $s$) to their flat-Earth counterparts
(subscript $f$). Its vertical coordinate is
\begin{equation}
    z = R_E\ln(r/R_E),
\end{equation}
where $R_E$ is the radius of the Earth. The moduli and density are scaled as
\begin{align}
    A_f(z) &= (r/R_E)^p A_s(r), &F_f(z) &= (r/R_E)^p F_s(r), \nonumber\\
    C_f(z) &= (r/R_E)^p C_s(r), &L_f(z) &= (r/R_E)^p L_s(r), \nonumber\\
    N_f(z) &= (r/R_E)^p N_s(r), &\rho_f(z) &= (r/R_E)^{2+p}\rho_s(r),
\end{align}
where the exponent $p$ depends on the wave type. For the Rayleigh-wave comparison below, we use $p=0$ in this convention. This specifies the flat reference model used in the comparison; it is not a unique exact transformation for general P-SV motion \citep{Biswas1972-pr,Bhattacharya1997-fw,Bhattacharya2025-rm}.
For Love waves, we use $p=3$ \citep{Biswas1970-ae}. In the water layer of the Rayleigh-wave model, the flat-Earth transformation preserves the spherical density ($\rho_f=\rho_s$) and uses $C_f=(R_E/r)^2C_s$.
We illustrate the transformation for Rayleigh waves (Figure~\ref{fig:EFT}a) and Love waves (Figure~\ref{fig:EFT}b) using a model based on the Preliminary Reference Earth Model (PREM) \citep{DziewonskiAnderson1981} with a 3-km ocean, truncated at a spherical depth of 1000\,km over a homogeneous half-space.

Figure~\ref{fig:EFT}b compares the Love-wave residuals relative to spherical \texttt{Mineos} calculations \citep{Mineos-software} for $p=0$, 2, and 3. Section~\ref{subsec:gravity-effects} examines the Rayleigh-wave residuals in panel (a) at fixed EFT settings.

\subsection{Evaluation of gravitational effects}
\label{subsec:gravity-effects}

Gravity affects wave propagation in two ways: through the background gravitational field, and through the perturbation of the gravitational potential induced by displacement (self-gravitation). These two effects need not be significant over the same period range. In this section, we separate them to select an appropriate approximation for each in calculating Rayleigh-wave phase velocities at periods of approximately 1--100\,s.

Gravitational effects become increasingly important at longer periods and are non-negligible relative to elastic restoring forces at periods exceeding approximately 1000\,s \citep[e.g.,][]{Dahlen1998-hr}. At these longer periods, self-gravitation also becomes important, and formulations that account for it by treating the gravitational-potential perturbation as an additional dependent variable are well established \citep[e.g.,][]{Takeuchi1972-hk,Dahlen1998-hr}. A commonly used guideline is that the two gravitational effects become significant at periods longer than about 100\,s \citep{Komatitsch2002-global}.

For PREM, the errors in eigenfrequency or phase velocity caused by neglecting
self-gravitation generally decrease with increasing frequency and depend on
mode type. \citet{vanDriel2021-sg} consider the Cowling approximation adequate
above about 5--10\,mHz for most applications. The period range of this study,
approximately 1--100\,s, lies within this regime, so we neglect self-gravitation.

Background gravity requires separate consideration because the long-period guidelines above do not address models with an ocean layer, in which background gravity can affect Rayleigh waves at much shorter periods. We therefore retain the background gravitational field and first estimate its effect on phase velocity to assess whether it can be treated as a perturbation. The relative importance of gravity can be estimated by comparing gravitational and elastic restoring forces. For the fundamental acoustic modes of an ocean layer of thickness $h$ and sound speed $\alpha_w$, the ratio is of order
$\epsilon_f \sim gH_{\mathrm{eff}}/\alpha_w^2$,
where the relevant vertical scale is $H_{\mathrm{eff}}\sim [2\pi/(4h)]^{-1}$.
An analytical estimate for a uniform water layer over a rigid bottom is given in Supplementary Section~S1.3. For $h=3$\,km and $\alpha_w=1.5$\,km/s, it predicts a phase-velocity reduction of about 0.26\% at a representative period of approximately 5.7\,s, where the horizontal and vertical wavenumbers are comparable. The rigid-bottom acoustic cutoff period is 8\,s. This sub-percent estimate is consistent with the magnitude of the fluid contribution in the coupled ocean--solid model (Figure~\ref{fig:EFT}a), motivating a first-order treatment of background gravity.

We therefore define $\delta c_g$ as the change in phase velocity produced by background gravity at fixed frequency and evaluate it using the variational sensitivity kernel $K_g$:
\begin{equation}
    \delta c_g = \int_{-\infty}^{0} K_g(z)g(z)\,\mathrm{d}z .
\end{equation}
Here $K_g(z)=c\rho(z)y_1(z)y_3(z)/(\omega U I_1)$, where $I_1$ is the inertia integral of the complete nongravitating reference mode.

Along a smooth Rayleigh-wave mode branch, perturbing $k=\omega/c$ at
fixed $\omega$ gives $\delta k=-\omega\delta c_g/c^2$ to first order.
Linearizing $U=(\mathrm{d}k/\mathrm{d}\omega)^{-1}$ then yields the
first-order group-velocity correction due to background gravity
\begin{equation}
    \delta U_g = \frac{U^2}{c^2}
    \left[
      \left(\frac{2c}{U}-1\right)\delta c_g
      + \omega\frac{\mathrm{d}\delta c_g}{\mathrm{d}\omega}
    \right].
\end{equation}
Here $c$ and $U$ are the phase and group velocities at $\omega$ in the
nongravitating reference model. The derivative
$\mathrm{d}\delta c_g/\mathrm{d}\omega$ can be estimated by a centered
finite difference of $\delta c_g$ evaluated at $\omega\pm\Delta\omega$,
following the same mode branch with the reference structure and $g(z)$
held fixed. Because of the frequency derivative, the group-velocity
correction can differ from the phase-velocity correction in both
magnitude and sign.

Supplementary Section~S3.1 derives $K_g$ for a fluid layer and extends the result to a coupled fluid--solid system. Evaluating the phase-velocity correction integral for $\delta c_g$ separately over the water column and the solid quantifies both contributions to first order under the Cowling approximation without constructing a gravity-dependent solid Haskell matrix. This isolates the effect of fluid gravity at short periods where Rayleigh waves couple with ocean acoustic modes. Guidelines based on long-period behavior often lead to neglect of background gravity at these periods. Gravity can also affect quantities other than phase velocity, including wave amplitudes and hence the ellipticity of Rayleigh-wave particle motion \citep{Tanimoto2005-jr}.

Figure~\ref{fig:EFT}a compares Rayleigh-wave phase velocities over approximately 1--100\,s calculated with \texttt{Disper26} for the flattened PREM-like model with a 3-km ocean (without gravity, with the constant-$g$ fluid Cowling propagator of Supplementary Section~S1, and with the fluid and solid $K_g$ corrections using the PREM gravity profile) against the corresponding spherical \texttt{Mineos} calculation under the Cowling approximation. The residual is defined as
$\delta c=c_{\mathrm{Mineos}}-c_{\mathrm{flat}}$. Percentages below are relative to $c_{\mathrm{Mineos}}$ at the corresponding period.

For the nongravitating flat-Earth calculation, the short-period residual magnitude reaches about 6\,m/s (0.28\%) near 7\,s. It is largely removed by including ocean-layer background gravity through either the fluid Cowling propagator or the fluid $K_g$ correction, indicating that this short-period discrepancy is dominated by gravity in the water column. The signed phase-velocity shift from fluid gravity is about $-0.3\%$ near 7\,s. At longer periods, however, a systematic residual remains after applying the fluid Cowling correction (the EFT + fluid Cowling curve in Figure~\ref{fig:EFT}a), indicating a non-negligible contribution from background gravity in the solid. The solid phase-velocity shift varies nonmonotonically with period and changes sign, reaching about $-0.07\%$ near 30--40\,s.
Adding the solid $K_g$ term to the fluid Cowling calculation reduces the residual magnitude at 100\,s from 2.713 to 0.557\,m/s. With the fluid and solid $K_g$ corrections applied to the nongravitating flat-Earth solution, the maximum absolute residual is 0.899\,m/s (about 0.023\%) over the 22 sampled periods. The remaining discrepancy may reflect the Earth-flattening approximation, spherical Cowling gradient terms omitted in the flat-Earth kernel, higher-order gravity effects, and differences between the two numerical formulations.

The agreement at the sampled periods supports a first-order background-gravity correction to Rayleigh-wave phase velocities in this model.
For repeated forward calculations, the correction computed for a reference model can be added to nongravitating solutions if the corrected phase velocities meet the required accuracy across the model perturbations of interest.

\section{Mode counting and mode identification}
\label{sec:mode-counting}

Given a suitable initial phase-velocity estimate, a shooting method can efficiently track the selected dispersion branch by continuation.
However, continuation alone does not verify that the resulting solution belongs to the intended mode branch. This becomes important when neighboring modes are closely spaced, for example in models containing low-velocity zones, where a mode search may jump from one branch to another.

In global normal-mode seismology, this ambiguity is commonly resolved by supplementing the shooting method with a mode-counting algorithm \citep{Woodhouse1988-oi,Woodhouse2015-yq}.
Mode counting is standard for spherically symmetric Earth models and independently checks the mode numbers of roots found by continuation.
Here we incorporate the same idea into the horizontally layered flat-Earth formulation.

For a spherically symmetric Earth model, \citet{Woodhouse2015-yq} defines a surface phase that passes through successive integers as frequency increases through the eigenfrequencies at a given spherical harmonic degree. In our flat-Earth model, we hold the angular frequency $\omega$ fixed and search for roots in phase velocity $c$, with $k=\omega/c>0$. We assign mode number zero to the fundamental mode.
  
Following the oriented-crossing approach used in \texttt{Mineos} \citep{Mineos-software}, we evaluate the count during upward propagation through the layers. At each trial velocity, we locate the zeros of a scalar quantity $q(z)$ and use a second quantity $t(z)$ to determine the direction of each crossing. For Rayleigh waves in the solid, $q=Y_{24}$ is the determinant formed from the normal and shear tractions of the two independent solutions that decay in the lower half-space. At a solid free surface, its vanishing gives the Rayleigh-wave secular condition. The pairs $(q,t)$ used in the solid layers are
\begin{align}
&\text{Love waves:}\notag\\
&\quad q(z)=y_2(z),\quad t(z)=y_1(z)\\
&\text{Rayleigh waves in the solid:}\notag\\
&\quad q(z)=Y_{24}(z),\quad
t(z)=-\bigl[Y_{23}(z)+Y_{14}(z)\bigr].
\label{eq:mode-count-minor-pair}
\end{align}
For Rayleigh waves in the solid, both $q$ and $t$ are formed from minors of the two independent P-SV solutions. Where $q\ne 0$, the ratio $-t/q$ is the trace of the solid compliance matrix (Supplementary Section~S6). At each simple zero of $q$, the sign of $t\,\mathrm{d}q/\mathrm{d}z$ determines the crossing orientation.

At fixed angular degree, the regularity condition at the center sets a frequency-independent reference for counting spherical normal modes \citep{Woodhouse2015-yq}. In a flat, layered model, the lower boundary condition requires decay at infinite depth. For solid P-SV waves, we initialize the upward propagation at the top of the half-space with the minors formed from its two independent decaying solutions. Even in the absence of overlying layers, a homogeneous elastic half-space with a free surface supports a Rayleigh wave. At the Rayleigh-wave phase velocity, $Y_{24}$ vanishes at every depth, so there is no isolated crossing to count. We therefore obtain the initial signed Rayleigh-wave count from the analytical half-space state. Supplementary Section~S6 gives the rules for combining the half-space contribution with signed crossings in the overlying layers.
  
With this reference established, we evaluate the mode count $\mathcal{N}(c)$ at fixed angular frequency $\omega$. As the trial phase velocity $c$ increases, the positive horizontal wavenumber $k=\omega/c$ decreases. Let $c_1<c_2$ be two trial phase velocities that do not coincide with roots. We interpret $\mathcal{N}(c_2)-\mathcal{N}(c_1)$ as the number of Love- or Rayleigh-wave roots in $(c_1,c_2)$ if each root in the interval is simple and corresponds to a trapped mode with positive group velocity $\mathrm{d}\omega/\mathrm{d}k>0$ (Supplementary Section~S6).

The mode count identifies the order of the roots in phase velocity. It does not necessarily track the physical character of a mode through mode interactions, nor does it resolve multiple or nearly degenerate roots. For the smooth, isolated branches considered below, we use mode counting to verify that we follow the same mode throughout the convergence and sensitivity analyses.

\section{Richardson extrapolation for continuously varying structure}
\label{sec:romberg}

Romberg integration is a familiar application of Richardson extrapolation: approximations computed at successively smaller step sizes are combined to eliminate successive terms in an even-power error expansion. The same principle applies beyond numerical quadrature whenever the quantity of interest has the corresponding asymptotic error structure.

Here we apply this principle to the matrix method for continuously varying structure. The method uses analytical solutions within homogeneous layers (the Haskell matrix), so that a continuously varying medium is represented by a piecewise-constant model. We first use a scalar ordinary differential equation (ODE) to illustrate how the error introduced by this layer approximation affects both the propagated solution and a parameter determined by a boundary condition. We then extend the argument to the SH (Love-wave) and P-SV (Rayleigh-wave) eigenvalue problems.

\subsection{A scalar ordinary differential equation}
As a simple example of an eigenvalue problem, we consider the scalar first-order ODE
\begin{equation}
  \frac{\mathrm{d}y(k,z)}{\mathrm{d}z} = \nu(k,z)y(k,z),
\end{equation}
subject to the homogeneous boundary condition
\begin{equation}
  y(k,0)=Y_0\,y(k,-H),
\end{equation}
where $\nu$ is sufficiently smooth in $z$ and $k$, and $Y_0\ne0$ is prescribed independently of $k$ and the discretization. We fix the arbitrary amplitude of the solution by imposing the normalization $y(k,-H)=1$. Integrating from $z=-H$ to $z=0$ then gives
\begin{equation}
  y(k,0) =
  \exp\!\left(
    \int_{-H}^{0}\nu(k,z)\,\mathrm{d}z
  \right).
\end{equation}
We seek an eigenvalue $k_{\mathrm{true}}$ satisfying
\begin{equation}
  y(k_{\mathrm{true}},0)=Y_0.
\end{equation}

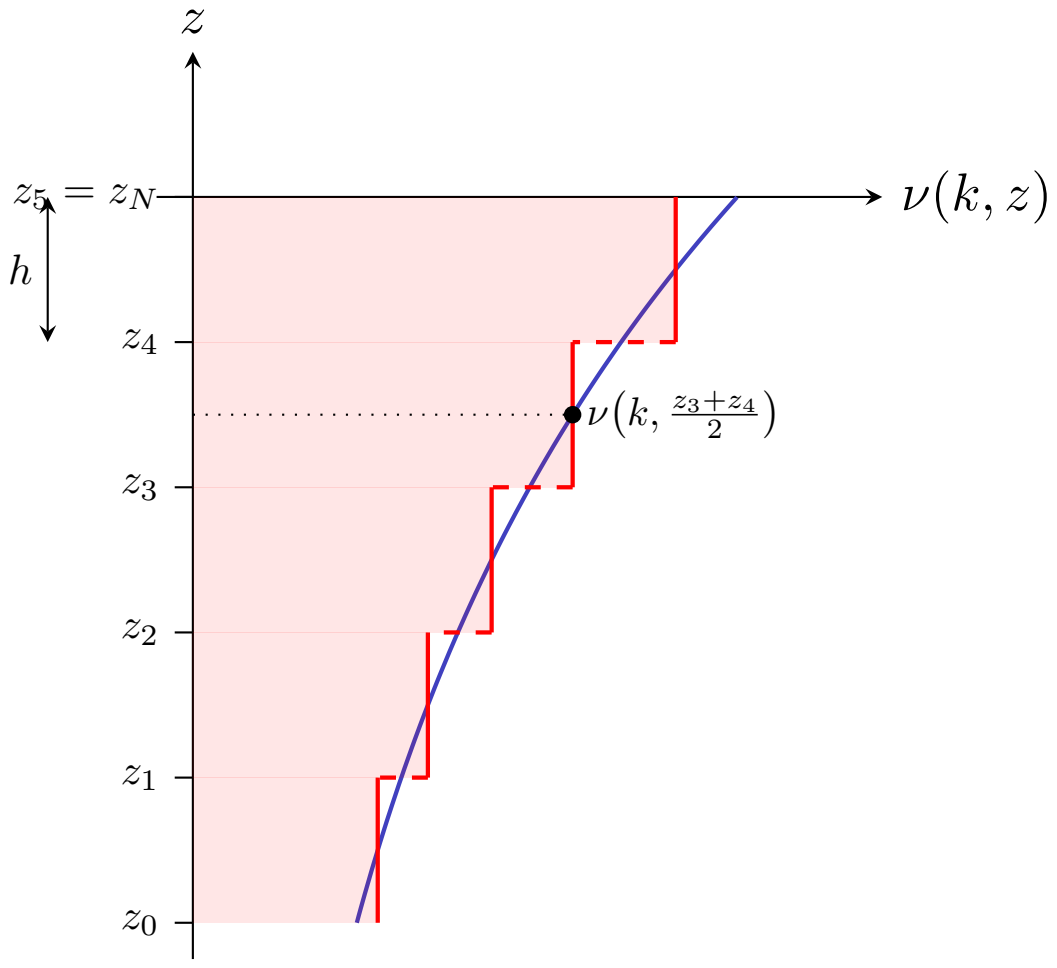
\begin{figure}
    \centering
    \begin{tikzpicture}[>=stealth, scale=1.2]

    \def\h{0.8}       
    \def\Nnum{5}      
    \def\zNheight{\Nnum*\h} 
    \def\amax{3.5}    

    \draw[->] (0, -0.2) -- (0, \zNheight + 0.8) node[above] {$z$};
    
    \draw[->] (-0.2, \zNheight) -- (\amax + 0.3, \zNheight) node[right] {$\nu(k,z)$};

    \draw[thick, blue!50!gray, domain=0:\zNheight, samples=100] 
        plot ({3.0*exp(-0.3*(\zNheight-\x))}, \x);

    \foreach \i in {0,1,2,3,4} {
        \pgfmathsetmacro{\zi}{\i*\h}
        \pgfmathsetmacro{\zip}{(\i+1)*\h}
        \pgfmathsetmacro{\zmid}{(\zi+\zip)/2}
        
        \pgfmathsetmacro{\amid}{3.0*exp(-0.3*(\zNheight-\zmid))}
        
        \draw[thick, red] (\amid, \zi) -- (\amid, \zip);
        
        \ifnum\i>0
            \pgfmathsetmacro{\aprev}{3.0*exp(-0.3*(\zNheight-(\zmid-\h)))}
            \draw[thick, red, dashed] (\amid, \zi) -- (\aprev, \zi);
        \fi
        
        \fill[red, opacity=0.1] (0, \zi) rectangle (\amid, \zip);
        
        \draw (0, \zi) -- (-0.1, \zi) node[left, scale=0.8] {$z_{\i}$};
    }
    
    \draw (0, \zNheight) -- (-0.1, \zNheight) node[left, scale=0.8] {$z_5 = z_N$};

    \def\idx{3} 
    \pgfmathsetmacro{\zmidex}{(\idx+0.5)*\h}
    \pgfmathsetmacro{\amidex}{3.0*exp(-0.3*(\zNheight-\zmidex))}
    
    \draw[dotted, black] (0, \zmidex) -- (\amidex, \zmidex);
    \filldraw[black] (\amidex, \zmidex) circle (1.2pt);
    
    \node[right, scale=0.75] at (\amidex, \zmidex) 
        {$\nu\!\left(k,\frac{z_3 + z_4}{2}\right)$};

    \draw[<->] (-0.8, \zNheight) -- (-0.8, \zNheight-\h) node[midway, left, scale=0.8] {$h$};

\end{tikzpicture}
    \caption{Midpoint layer approximation of the scalar ODE used to illustrate Richardson extrapolation. The discretized model consists of homogeneous layers with $\nu(k,z)$ replaced by its midpoint value in each layer.
    }
    \label{fig:Romberg_sch}
\end{figure}

To approximate the continuously varying coefficient, we divide $[-H,0]$ into $N$ uniform layers of thickness $h=H/N$ and replace $\nu(k,z)$ within each layer $n$ by its value at the midpoint $\bar z_n$. We use angle-bracketed superscripts to label quantities computed with $N$ layers. The exact boundary value for this piecewise-constant model is
\begin{equation}
  y^{\langle N\rangle}(k,0)  
  = \exp\!\left(h\sum_{n=1}^{N}\nu(k,\bar z_n)\right).
\end{equation}
Thus, each layer is integrated exactly; the approximation arises from replacing the continuously varying coefficient by its midpoint values. Figure~\ref{fig:Romberg_sch} illustrates the approximation of $\nu(k,z)$ by its midpoint value in each layer.

The exponent in $y^{\langle N\rangle}(k,0)$ is the composite midpoint approximation to the integral in the exponent of $y(k,0)$. For sufficiently smooth $\nu$, the quadrature error at $k=k_{\mathrm{true}}$
has an asymptotic expansion in even powers of $h$:
\begin{equation}
  h\sum_{n=1}^{N}\nu(k_{\mathrm{true}},\bar z_n)
  - \int_{-H}^{0}\nu(k_{\mathrm{true}},z)\,\mathrm{d}z
  = b_1h^2+b_2h^4+b_3h^6+\mathcal O(h^8),
\end{equation}
where the coefficients $b_1, b_2, \ldots$ are independent of $h$. Since $y(k_{\mathrm{true}},0)=Y_0$, exponentiation yields
\begin{equation}  \label{eq:scalar-boundary-residual}
    y^{\langle N\rangle}(k_{\mathrm{true}},0)-y(k_{\mathrm{true}},0)
    = Y_0\biggl[
      b_1h^2 + \left(b_2+\frac{b_1^2}{2}\right)h^4 + \left(b_3+b_1b_2+\frac{b_1^3}{6}\right)h^6
    \biggr]
    + \mathcal O(h^8).
\end{equation}
Thus, the boundary error inherits its even-power structure from the midpoint quadrature error.

Assume that $k_{\mathrm{true}}$ is a simple root (i.e., $\partial_k y(k_{\mathrm{true}},0)\ne0$), and let $k^{\langle N\rangle}$ denote the nearby eigenvalue satisfying the same boundary condition
in the layered model. Writing $\Delta k=k^{\langle N\rangle}-k_{\mathrm{true}}$, we subtract the exact boundary condition $y(k_{\mathrm{true}},0)=Y_0$ from the layered boundary condition and Taylor-expand $y^{\langle N\rangle}(k^{\langle N\rangle},0)$ about $k_{\mathrm{true}}$ to obtain
\begin{equation}
  0 = \bigl[y^{\langle N\rangle}(k_{\mathrm{true}},0)-y(k_{\mathrm{true}},0)\bigr]
  + \partial_k y^{\langle N\rangle}(k_{\mathrm{true}},0)\,\Delta k
  + \mathcal O(\Delta k^2).
\end{equation}
Assuming that the layer-approximation error admits a sufficiently smooth, uniform expansion in even powers of $h$ near $k_{\mathrm{true}}$, we seek a corresponding expansion for $\Delta k$ and match coefficients of like powers of $h^2$ in the preceding equation.
At each order, the new coefficient of $\Delta k$ enters linearly with the factor $\partial_k y(k_{\mathrm{true}},0)$. Since this factor is nonzero at a simple root, we can determine the coefficients successively, yielding
\begin{equation}
  k^{\langle N\rangle} = k_{\mathrm{true}}+C_1h^2+C_2h^4+C_3h^6+\mathcal O(h^8).
\end{equation}

Richardson extrapolation can therefore be applied directly to the sequence $k^{\langle N\rangle}$.
The leading error term can be eliminated using two step sizes, $h$ and $h/2$:
\begin{align}
  k^{\langle N\rangle}    &= k_{\mathrm{true}}+C_1h^2+\mathcal O(h^4),\\
  k^{\langle 2N\rangle} &= k_{\mathrm{true}}+\frac{C_1h^2}{4}+\mathcal O(h^4).
\end{align}
Combining these two levels eliminates the $h^2$ term:
\begin{equation}
  \frac{4k^{\langle 2N\rangle}-k^{\langle N\rangle}}{3}
  = k_{\mathrm{true}}+\mathcal O(h^4).
\end{equation}

Higher-order errors can be eliminated by repeated extrapolation. Let $N_0$ be the number of layers on the coarsest grid and $N_\ell=2^\ell N_0$ the number at refinement level $\ell=0,1,\ldots$. Successive error terms are canceled using the recurrence
\begin{equation}
    \bar{k}(\ell,m) = \bar{k}(\ell,m-1) + \frac{\bar{k}(\ell,m-1)-\bar{k}(\ell-1,m-1)}{4^m-1}.
\end{equation}
Here $\bar{k}(\ell,0)=k^{\langle N_\ell\rangle}$ is the unextrapolated value at level $\ell$, and the recurrence is used for $1\le m\le\ell$. We refer to the array $\bar{k}(\ell,m)$ as the Romberg table, with $m$ labeling its extrapolation columns. For a simple root in the asymptotic regime, the expected errors in columns 0, 1, and 2 scale as $h^2$, $h^4$, and $h^6$, respectively. Each entry must correspond to the same isolated mode branch. Near a mode cutoff, the desired root may be absent from a coarse layer approximation; a Romberg table requiring that missing root cannot be constructed. Mode counting identifies existing roots but does not remove this limitation.

\subsection{SH waves}
For SH (Love) waves, the depth evolution of the two-component state vector $\bm{y}(z) = [y_1(z), y_2(z)]^T$ (Section~\ref{sec:matrix-framework}) is governed by the linear matrix ODE:
\begin{equation}
    \frac{\mathrm{d} \bm{y}(z)}{\mathrm{d}z} = \bm{G}(\omega,c,z) \bm{y}(z),
\end{equation}
where $\bm{G}$ is the $2 \times 2$ coefficient matrix depending on angular frequency $\omega$, phase velocity $c$, and depth $z$. In the homogeneous approximation of layer $n$, $\bm{G}_n$ uses the material properties at the layer midpoint $\bar z_n$.

When the stratified medium is discretized into $N$ layers of uniform thickness $h$, the surface state vector $\bm{y}^{\langle N\rangle}(0)$ is obtained by propagating the bottom boundary condition $\bm{y}(-H)$ upward via the product of the layer propagators $\bm{A}_n = \exp(\bm{G}_n h)$:
\begin{equation}
    \bm{y}^{\langle N\rangle}(0) = \bm{A}_N\bm{A}_{N-1}\cdots\bm{A}_1 \bm{y}(-H).
\end{equation}
At fixed $\omega$, the analytical half-space boundary state depends smoothly on the trial phase velocity $c$ within the assumed trapped-mode regime, but not on the subdivision size $h$. We search for the numerical phase velocity $c^{\langle N\rangle}$ such that the free-surface traction vanishes: $y_2^{\langle N\rangle}(0) = 0$.

Because the $2 \times 2$ coefficient matrix $\bm{G}_n$ is evaluated symmetrically at the layer midpoint, the product of the corresponding non-commuting propagators $\bm{A}_n$ acts as a symmetric one-step product integrator  \citep{Gragg1965-lp}. For sufficiently smooth coefficients and an isolated simple root, the asymptotic error expansion of the phase velocity $c^{\langle N\rangle}$ contains only even powers of $h$:
\begin{equation}
    c^{\langle N\rangle} = c_{\mathrm{true}} + C_1 h^2 + C_2 h^4 + C_3 h^6 + \mathcal{O}(h^8).
    \label{eq:c-even-expansion}
\end{equation}
In the asymptotic regime, a single Richardson step, denoted by $R[\cdot]$, cancels the leading error term to produce the fourth-order estimate $R[c^{\langle N\rangle}] \equiv (4c^{\langle 2N\rangle}-c^{\langle N\rangle})/3 = c_{\mathrm{true}} + \mathcal{O}(h^4)$.

\subsection{P-SV waves}
For the coupled P-SV wave system, the depth evolution of the minor vector $\bm{Y}(z)$ (composed of $2 \times 2$ minors formed from independent displacement--traction solutions) is governed by the linear matrix ODE:
\begin{equation}
    \frac{\mathrm{d} \bm{Y}(z)}{\mathrm{d}z} = \bm{D}(\omega,c,z) \bm{Y}(z),
\end{equation}
where $\bm{D}$ is the minor coefficient matrix depending on $\omega$, $c$, and $z$; $\bm{D}_n$ is evaluated at the midpoint $\bar z_n$ of layer $n$.

When the medium is discretized into $N$ uniform layers of thickness $h$, the surface boundary vector $\bm{Y}^{\langle N\rangle}(0)$ is obtained by propagating the bottom boundary condition $\bm{Y}(-H)$ upward via the product of the minor propagators $\bm{b}_n = \exp(\bm{D}_n h)$:
\begin{equation}
    \bm{Y}^{\langle N\rangle}(0) = \bm{b}_N\bm{b}_{N-1}\cdots\bm{b}_1 \bm{Y}(-H).
\end{equation}
The Rayleigh-wave secular function is the minor component $\Delta_{\mathrm R} \equiv Y_{24}^{\langle N\rangle}(0)$, which vanishes when the free-surface traction vanishes; the roots satisfy $\Delta_{\mathrm R}=0$.

By the same symmetric midpoint argument as in the SH case \citep{Gragg1965-lp}, evaluating the numerical propagator at the exact phase velocity $c_{\mathrm{true}}$ under the same smoothness assumptions gives an asymptotic free-surface residual in even powers of $h$:
\begin{equation}
  \Delta_{\mathrm R}(c_{\mathrm{true}},h)
  = a_1h^2+a_2h^4+a_3h^6+\mathcal O(h^8).
\end{equation}
Under the same simple-root condition, expanding $\Delta_{\mathrm R}(c^{\langle N\rangle},h)=0$ about $c_{\mathrm{true}}$ recovers the even-power expansion in equation~\eqref{eq:c-even-expansion} for Rayleigh waves. Material discontinuities must remain explicit layer boundaries throughout refinement.

For both SH and P-SV waves, eigenfunction values inherit this error structure. Given a smooth, consistent normalization along the isolated branch, the even-power expansions of the propagators and discrete root carry over to any depth kept as a layer boundary across refinements, allowing componentwise extrapolation. The reconstruction and normalization conventions are given in Supplementary Section~S5.

We calculate group velocity at each refinement level from derivatives of the secular function (Section~\ref{subsec:ad-group-velocity}). Along the same isolated mode branch, we assume that the phase-velocity expansion can be differentiated term by term with respect to frequency and that the differentiated remainder retains its order in layer thickness. If the denominator in the group-velocity expression stays bounded away from zero, the group-velocity error then has an even-power expansion in layer thickness and we can apply the same extrapolation. The node sensitivities and Hessians in Section~\ref{sec:ad} are extrapolated separately, under the assumptions stated below; the layer integrals used for them are specified in Supplementary Section~S5.

Figures~\ref{fig:PREM}--\ref{fig:prem-convergence} use a solid PREM-like VTI test model with eight nodes, including paired nodes at discontinuities, and a homogeneous lower half-space. Density and elastic moduli are interpolated linearly between distinct-depth nodes; we refer to such a node-based model as a grid model, in contrast to a layer-cake model. The flattened test model uses $p=2$ in the Earth-flattening convention of Section~\ref{subsec:eft}. Its density and elastic-modulus profiles are held fixed as the layer subdivision is refined. The same model is used for both wave types; this convergence test is distinct from the wave-dependent EFT comparison in Figure~\ref{fig:EFT}.
At subdivision level $\ell$, every interval between adjacent distinct-depth grid nodes is subdivided into $2^\ell$ uniform flat-depth midpoint sublayers, giving proportional refinement $h/h_0=2^{-\ell}$ within each segment while keeping both material discontinuities and internal $C^1$ slope-discontinuity nodes as fixed sublayer boundaries throughout refinement. At 0.15\,Hz, the independent adaptive Romberg calculations for Rayleigh and Love waves both stop at level 7. Their differences from the level-8 references are below the resolution set by the $10^{-12}$\,km/s root tolerance. The brief pre-asymptotic plateau at coarse levels for Love waves (Figure~\ref{fig:prem-convergence}b) occurs before the thin upper crustal layers resolve the vertical shear-wave phase. The full model and numerical settings are archived with the figure-generation scripts.

\begin{figure*}
    \centering
    \includegraphics[width=\linewidth]{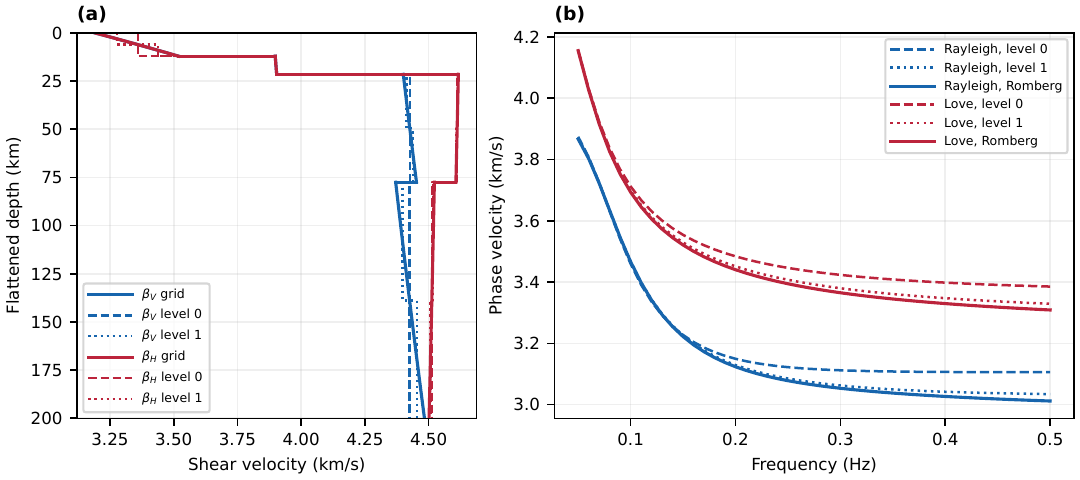}

    \caption{(a) $\beta_V$ and $\beta_H$ profiles of the VTI PREM-like grid model and its piecewise-constant approximations at subdivision levels 0 and 1. (b) Fundamental-mode Rayleigh- and Love-wave phase velocities for those two piecewise-constant models and the grid calculation with Richardson extrapolation. Levels 0 and 1 denote layer-subdivision levels, not extrapolation orders.}
    \label{fig:PREM}
\end{figure*}

\begin{figure*}
    \centering
    \includegraphics[width=\linewidth]{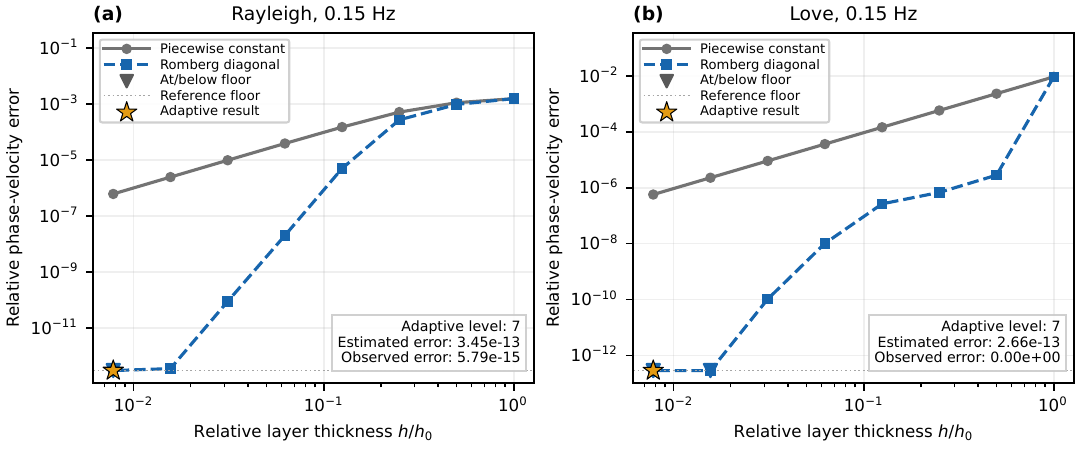}
    \caption{Phase-velocity convergence at 0.15\,Hz for the model in Figure~\ref{fig:PREM} for (a) Rayleigh and (b) Love waves. Errors use the level-8 diagonal entry $c_{\mathrm{ref}}$ of the Romberg table as reference. Circles show piecewise-constant calculations and squares show diagonal entries of the Romberg table. Stars mark independent adaptive calculations initialized with the level-0 phase velocity. Downward triangles indicate errors at or below the displayed reference-resolution floor, defined as $\max(\tau_{\mathrm{root}}/|c_{\mathrm{ref}}|,\,|c_{7,7}-c_{\mathrm{ref}}|/|c_{\mathrm{ref}}|,\,10\varepsilon_{\mathrm{mach}})$ with $\tau_{\mathrm{root}}=10^{-12}$\,km/s; an annotated observed error of \texttt{0.00e+00} indicates agreement with the level-8 reference to double precision rather than an exact continuous error of zero.}
    \label{fig:prem-convergence}
\end{figure*}

\subsection{Richardson extrapolation of sensitivity kernels and Hessians}
The same extrapolation strategy can be applied to derived observables when their discretization errors admit compatible even-power expansions. The assumptions are a smooth, isolated mode, a consistent eigenfunction normalization, fixed material interfaces, and sufficient regularity of both the expansion coefficients and the differentiated remainder.

At fixed $\omega$, let $c^{\langle N\rangle}(\bm p)$ denote the phase velocity
computed using $N$ layers for model parameters $\bm p$.
More generally, the Richardson-extrapolated phase velocity is a weighted sum
of estimates at successive grid resolutions:
\begin{equation}
  R[c^{\langle N_0\rangle}](\bm p)
  = \sum_{\ell=0}^{J-1}w_\ell c^{\langle N_\ell\rangle}(\bm p),
  \qquad N_\ell=2^\ell N_0,
\end{equation}
where $N_0$ is the coarsest layer count and $w_\ell$ are the extrapolation weights for the $J$ refinement levels $\ell=0,\ldots,J-1$.
For fixed grids and parameter-independent weights,
extrapolation commutes with parameter differentiation:
\begin{equation}
  \partial_{\bm p}R[c^{\langle N_0\rangle}]
  = \sum_{\ell=0}^{J-1}w_\ell
    \partial_{\bm p}c^{\langle N_\ell\rangle}
  = R[\partial_{\bm p}c^{\langle N_0\rangle}].
\end{equation}
Commutativity alone, however, does not determine
the convergence order of the derivatives.
We write the phase-velocity error expansion as
\begin{equation}
  c^{\langle N\rangle}(\bm p)
  = c_{\mathrm{true}}(\bm p)
    + C_1(\bm p)h^2 + r^{\langle N\rangle}(\bm p).
\end{equation}
Here, $r^{\langle N\rangle}(\bm p)$ denotes the $\mathcal O(h^4)$ remainder after subtracting the leading $h^2$ error term. We further assume that its parameter derivatives $\partial_{\bm p}r^{\langle N\rangle}$ also remain $\mathcal O(h^4)$ uniformly in a neighborhood of the reference model. One Richardson step then gives
\begin{equation}
  R[\partial_{\bm p}c^{\langle N\rangle}]
  = \partial_{\bm p}c_{\mathrm{true}} + \mathcal O(h^4).
\end{equation}
The same argument applies to the Hessian discussed in Section~\ref{sec:ad}, with entries $\partial_{p_i}\partial_{p_j}c^{\langle N\rangle}$. The Hessian converges at fourth order after one Richardson step if all second-order parameter derivatives of $r^{\langle N\rangle}(\bm p)$ are uniformly $\mathcal O(h^4)$ in the same neighborhood.

Symmetric propagation motivates the even-power expansion \citep{Gragg1965-lp}. The convergence order for sensitivities and Hessians depends on the bounds on the differentiated remainder \citep[cf.][]{Giles2002-ok}. We check the computed derivatives against independent AD and finite-difference estimates in Sections~\ref{sec:ad} and~\ref{sec:plan-l}.

Fixing the refinement sequence and explicit interface boundaries along a single isolated branch ensures that no parameter-dependent remeshing, adaptive stopping, or root switching enters the differentiation.

\section{Computational performance: comparison with \texttt{DISPER80}}
\label{sec:prem-cmp}

We assess the computational performance of \texttt{Disper26} by comparing direct phase-velocity calculations with \texttt{DISPER80} \citep{Saito1988-po} across layer-cake and continuously varying models. All calculations compute only phase velocities for the fundamental Rayleigh and Love modes at periods of 5--50\,s in 1-s steps (46 points). The solid PREM-derived model extends to a spherical depth of 300\,km (307.441\,km after flattening). In the layer-cake test, we compare the phase velocities from the two matrix methods directly for the same isotropic model with 56 finite layers over a half-space. For the continuous VTI profiles, the codes compute phase velocities using Richardson extrapolation in \texttt{Disper26} and Runge--Kutta--Gill integration in \texttt{DISPER80}. Both codes were compiled with the same optimization flags (\texttt{-O3 -march=native -fcx-limited-range -fno-math-errno}).

\texttt{Disper26} evaluates the period sequence through a single C++ call, reusing root information and refined meshes. Because \texttt{DISPER80} tracks the branch by period continuation without mode counting, we compare \texttt{Disper26} under three verification policies: unchecked continuation, mode verification only at initialization and recovery, and mode verification at every period and refinement level. For the continuous VTI profiles, we selected each code's discretization to keep the maximum absolute phase-velocity error over the 46 periods below $10^{-4}$, $10^{-5}$, or $10^{-6}$\,km/s, using the level-8 \texttt{Disper26} solution as the reference. For these targets, \texttt{Disper26} used subdivision levels 2, 3, and 4 for Rayleigh waves and 1, 2, and 2 for Love waves. The corresponding \texttt{DISPER80} settings were 256, 512, and 1024 cells per 100\,km for Rayleigh waves and 64, 128, and 256 cells per 100\,km for Love waves.

\begin{figure}
\centering
\includegraphics[width=\linewidth]{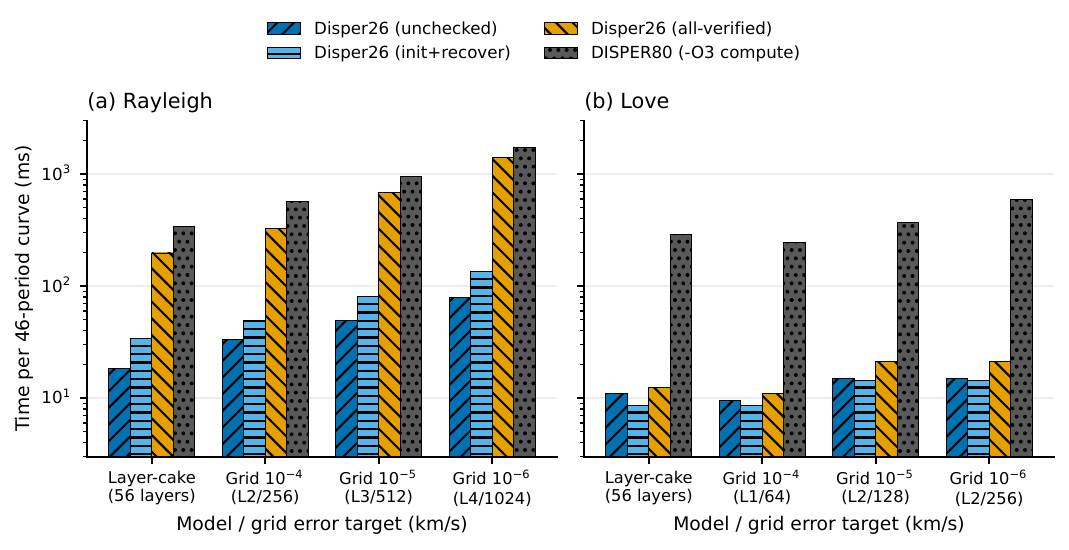}
\caption{Comparison of median compute times for (a)~Rayleigh- and (b)~Love-wave fundamental-mode dispersion curves (46 periods, 5--50\,s) calculated with \texttt{Disper26} and \texttt{DISPER80} on PREM-derived models.
Both codes were compiled with \texttt{-O3 -march=native -fcx-limited-range -fno-math-errno} and timed over nine repetitions on an AMD EPYC 9334 processor (excluding startup and file I/O). The layer-cake comparison uses the identical 56-layer isotropic model in both codes; the VTI grid columns meet common absolute phase-velocity error targets ($10^{-4}$, $10^{-5}$, and $10^{-6}$\,km/s), with the \texttt{Disper26} subdivision level and \texttt{DISPER80} cells per 100\,km listed beneath each target. Bars compare three \texttt{Disper26} verification policies against \texttt{DISPER80}.}
\label{fig:disper80-comparison}
\end{figure}

Figure~\ref{fig:disper80-comparison} compares the runtimes (excluding process startup and model I/O). At the $10^{-5}$\,km/s VTI error target, \texttt{Disper26} required 49.6, 81.6, and 686.7\,ms for Rayleigh waves (unchecked, initial+recovery, and all-point verified) and 15.1, 14.3, and 21.3\,ms for Love waves. \texttt{DISPER80} took 958.8 and 366.7\,ms, respectively. Across the three VTI targets, \texttt{DISPER80} took 17.1--21.6 times as long as \texttt{Disper26} under unchecked continuation (11.4--12.8 times with initial+recovery, and 1.2--1.7 times with all-point verification) for Rayleigh waves, and 24.3--39.2 times (25.6--41.6 and 17.2--27.7 times) for Love waves.

For the shared 56-layer model, where both codes use a matrix method, the \texttt{DISPER80}-to-\texttt{Disper26} time ratios (unchecked, initial+recovery, and all-point verified) were 18.3, 9.9, and 1.7 for Rayleigh waves and 26.2, 33.9, and 23.6 for Love waves (merging identical adjacent layers from 56 to 14 further reduces the \texttt{Disper26} times by a factor of about 2.5--3.6). Even with matched compiler optimization and physical models, the two codes differ in programming language, root-search heuristics, and verification options. The measured runtimes thus characterize the two implementations under the benchmark conditions.

\section{Automatic differentiation}
\label{sec:ad}

Automatic differentiation (AD) applies the chain rule to the elementary operations in a calculation, including the mapping from model parameters to material properties. We first illustrate its use in calculating group velocity and Rayleigh-wave ellipticity sensitivities from the analytical propagators. We then combine AD with variational phase-velocity kernels to calculate group-velocity kernels and phase-velocity Hessians. All derivatives follow a smooth, isolated mode branch with a simple secular root. For grid models, we retain a fixed sequence of layer refinements, as required by Section~\ref{sec:romberg}.

\subsection{Group velocity from the secular equation}
\label{subsec:ad-group-velocity}

Let the phase velocity $c$ satisfy the secular equation $\Delta(c,\omega,\bm{p})=0$, where $\omega$ is angular frequency, $\bm{p}$ denotes the material parameters (density and elastic constants) of the layers of a layer-cake model or of the nodes of a grid model, with $p_i$ denoting any one of them, and $\Delta$ is the free-surface condition of Section~\ref{sec:romberg} ($y_2^{\langle N\rangle}(0)$ for Love waves and $\Delta_{\mathrm R}$ for Rayleigh waves). In this section, $i,j$ label model parameters rather than state components. Layer thicknesses and interface depths are treated separately (Section~\ref{subsec:ad-group-sensitivity}). At fixed structure, implicit differentiation gives
\begin{align}   
 c_\omega &\equiv\frac{\partial c}{\partial\omega}=-\frac{\Delta_\omega}{\Delta_c},\nonumber\\
 U &=\left[\frac{\partial}{\partial\omega}\left(\frac{\omega}{c}\right)\right]^{-1}
   =\frac{c}{1-(\omega/c)c_\omega}.
 \label{eq:ad-group-velocity}
\end{align}
Here $\Delta_\omega$ and $\Delta_c$ are partial derivatives with the other arguments of $\Delta$ held fixed, evaluated at the selected root. We calculate these derivatives by forward-mode AD through the propagator recursion and use them to evaluate group velocity without computing the energy integrals in Supplementary Section~S2.

\subsection{Depth sensitivities of Rayleigh-wave ellipticity}
\label{subsec:ad-ellipticity}

We define signed Rayleigh-wave ellipticity as $\varepsilon=y_3/y_1$, using the upward vertical coordinate and the convention $u_z=y_1 e^{i(kx-\omega t)}$, $u_x=iy_3 e^{i(kx-\omega t)}$ in Section~\ref{sec:matrix-framework}. For propagation in the positive $x$ direction, negative and positive values of $\varepsilon$ indicate retrograde and prograde particle motion, respectively. We evaluate it at the solid free surface or, for a model with surface fluid layers, on the solid side of the seafloor, neglecting background gravity. At either boundary the shear traction vanishes, and the state is proportional to $[Y_{14},Y_{24},-Y_{12},0]^T$, giving $\varepsilon=-Y_{12}/Y_{14}$. This expression remains regular when the horizontal displacement crosses zero and also applies when fluid loading produces nonzero normal traction.

When $\varepsilon$ is treated as a function of $\bm{p}$, $c$, and $\omega$, its derivative at fixed frequency is
\begin{align}
  \left.\frac{\partial\varepsilon}{\partial p_i}\right|_{\omega,\Delta=0}
  &=\left.\frac{\partial\varepsilon}{\partial p_i}\right|_{c,\omega}
 +\left.\frac{\partial\varepsilon}{\partial c}\right|_{\bm{p},\omega}\left.\frac{\partial c}{\partial p_i}\right|_{\omega},\nonumber\\
 \partial_i c &\equiv \left.\frac{\partial c}{\partial p_i}\right|_{\omega}=-\frac{\Delta_{i}}{\Delta_c},
 \label{eq:ellipticity-total-derivative}
\end{align}
where $\Delta_i$ is the partial derivative of $\Delta$ with respect to $p_i$. 
Thus, the boundary state must be differentiated along the secular root, including the change in phase velocity. This is the same correction identified by \citet[equation~(12)]{Saito2006} for horizontal-to-vertical (H/V) sensitivities. Layer-cake and grid calculations retain the sign in both the value and its derivatives; the grid calculation extrapolates these signed quantities over the subdivision levels.

\begin{figure*}[htbp]
    \centering
    \includegraphics[width=180mm]{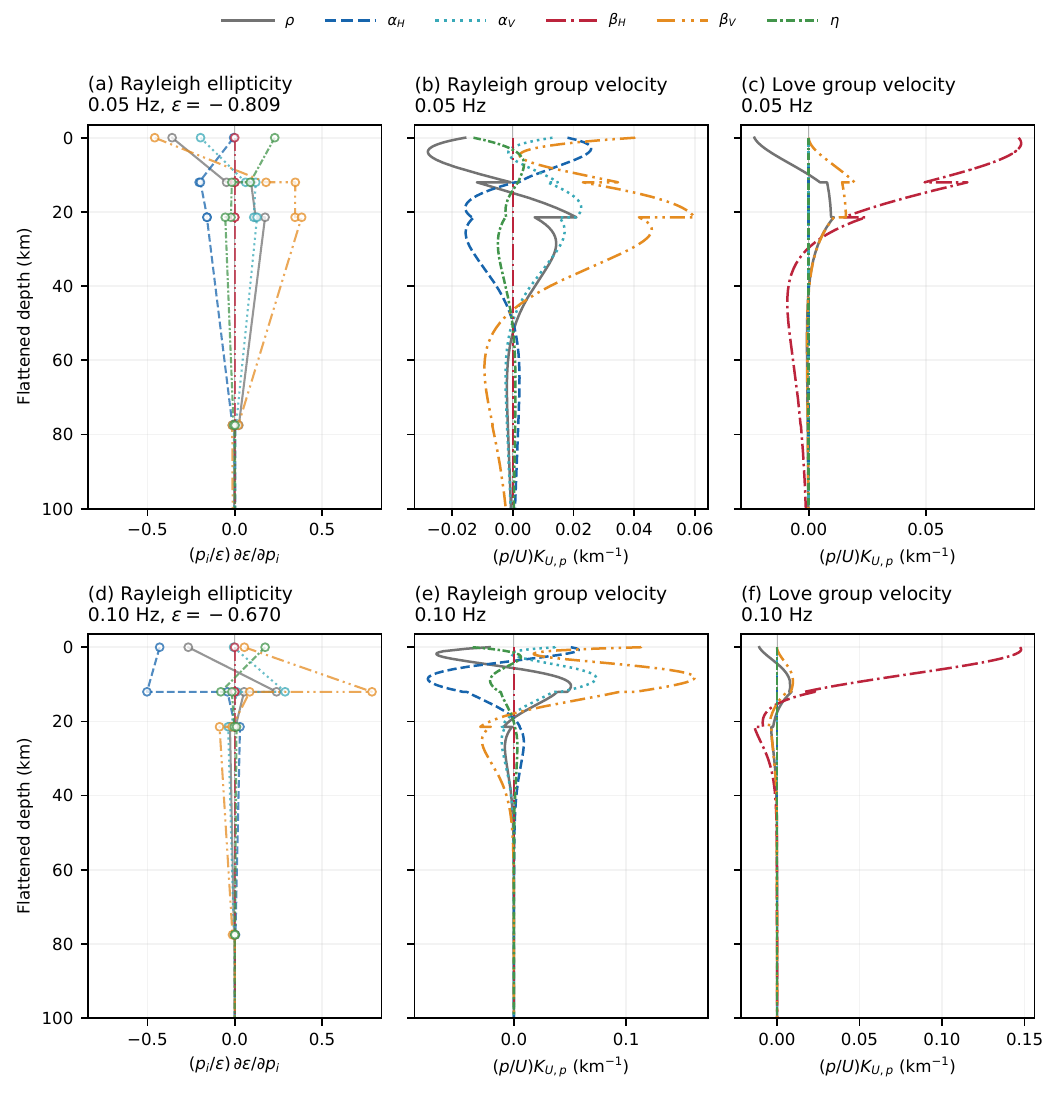}
    \caption{Depth sensitivities of fundamental modes in the eight-node model at 0.05\,Hz (top row) and 0.10\,Hz (bottom row). (a), (d) Dimensionless sensitivities $(p_i/\varepsilon)\,\partial\varepsilon/\partial p_i$ of signed Rayleigh-wave ellipticity to individual node parameters at fixed frequency and interface depths. Circles mark the discrete model nodes (including the surface node $z=0$) and thin lines connect adjacent nodes to guide the eye. (b), (e) Rayleigh-wave and (c), (f) Love-wave dimensionless group-velocity kernels $(p/U)K_{U,p}$ per kilometer of flattened depth, showing interface jumps reconstructed at subdivision level~8. Each kernel panel has its own horizontal scale. Line styles and colors identify the physical parameter varied, with the other parameters held fixed; $\beta_H$ sensitivities vanish identically for Rayleigh waves, and $\alpha_H$, $\alpha_V$, and $\eta$ sensitivities vanish identically for Love waves.}\label{fig:depth-sensitivities}
\end{figure*}

Figures~\ref{fig:depth-sensitivities}a and~\ref{fig:depth-sensitivities}d show depth sensitivities of the ellipticity for the fundamental Rayleigh mode at 0.05 and 0.10\,Hz, respectively, in the eight-node PREM-like model of Figure~\ref{fig:PREM}. We keep the interfaces fixed and interpolate density and stiffness between nodes. At each subdivision level, AD differentiates the surface-state ratio with respect to the node parameters via equation~\eqref{eq:ellipticity-total-derivative}. The sensitivities are extrapolated over levels 0--8 and transformed to the physical parameter basis $\rho$, $\alpha_H$, $\alpha_V$, $\beta_H$, $\beta_V$, and $\eta$. We compare these dimensionless node sensitivities, $(p_i/\varepsilon)\,\partial\varepsilon/\partial p_i$, with the group-velocity kernels at the same frequencies over the upper 100\,km of flattened depth. Each discontinuity is represented by two nodes at the same depth. Lines connect all eight nodes in order and extend toward the deepest node at approximately 200\,km, which also controls the homogeneous lower half-space. The Rayleigh-wave $\beta_H$ sensitivity vanishes in this parameterization.

We checked selected ellipticity sensitivities against centered finite differences. For each perturbed model, we recomputed the fundamental-mode phase velocity before evaluating ellipticity. The largest discrepancy, normalized by the largest absolute AD node sensitivity for the same parameter and frequency, was $1.1\times10^{-7}$. The largest normalized change between the level-7 and level-8 extrapolated nonzero sensitivity columns was $4.6\times10^{-12}$, indicating stability under further refinement.

\subsection{Depth sensitivity of group velocity}
\label{subsec:ad-group-sensitivity}

One way to calculate group-velocity sensitivities is to differentiate equation~\eqref{eq:ad-group-velocity} directly with respect to the structural parameters while accounting for the implicit dependence of phase velocity. Because equation~\eqref{eq:ad-group-velocity} already involves derivatives of the secular equation with respect to frequency and phase velocity, this approach requires nested automatic differentiation (Full AD).

An alternative is to differentiate the variational phase-velocity kernels in frequency.
For a fixed material parameter field $p(z)$ and fixed interfaces, define $K_{c,p}$ by $\delta c=\int_{-\infty}^0 K_{c,p}(z)\delta p(z)\,\mathrm{d}z$.
Differentiating $U^{-1}=\partial_\omega(\omega/c)$ gives
\begin{equation}
K_{U,p}(z)=U^2\partial_\omega
\left[\frac{\omega}{c^2}K_{c,p}(z)\right].
\label{eq:group-frequency-kernel}
\end{equation}
We evaluate equation~\eqref{eq:group-frequency-kernel} using first-order frequency AD of the variational phase-velocity kernel. The frequency derivative follows the same mode branch and includes the frequency dependence of phase velocity, eigenfunctions, and normalization; material parameters are held fixed. The variational expression supplies the structural derivative, so this approach requires only the additional frequency derivative.

We use the same relation to calculate the sensitivity to the thickness $h_n$ of layer $n$,
\begin{equation}
 \frac{\partial U}{\partial h_n}
  =U^2\partial_\omega
  \left[\frac{\omega}{c^2}\frac{\partial c}{\partial h_n}\right].
  \label{eq:group-geometric-sensitivity}
\end{equation}
The thickness derivative holds frequency, material parameters, and all other layer thicknesses fixed. The frequency derivative follows the same smooth mode branch at fixed structure. In a single-layer-over-half-space test ($h_1=10$\,km, 0.3\,Hz), AD evaluations of $\partial U/\partial h_1$ agree with centered finite differences ($\Delta h=10^{-4}$\,km) to relative discrepancies of $2.3\times 10^{-9}$ for Rayleigh waves and $1.7\times 10^{-12}$ for Love waves.

In grid models, we compute interface-depth sensitivities by moving the two nodes at an interface together. Node densities and stiffnesses, other interface depths, and the refinement topology remain fixed. The kernels below describe perturbations to material parameters at fixed interfaces.

For the same eight-node model, the middle and right columns of Figure~\ref{fig:depth-sensitivities} show the Rayleigh-wave (b, e) and Love-wave (c, f) group-velocity kernels, respectively. We use frequency AD to obtain the group-velocity kernels. At each of the three material interfaces, the plotted line joins the limiting samples. For validation, we evaluate group-velocity sensitivities to grid-node parameters in three ways, using the same phase-velocity roots at levels 0--8. To obtain the projected node kernels, we integrate the continuous kernels within each homogeneous layer (Supplementary Section~S5), include the analytic half-space contribution, and apply the midpoint-interpolation Jacobian in density and stiffness before extrapolating across levels. The direct frequency-AD calculation applies equation~\eqref{eq:group-frequency-kernel} to the variational phase-velocity sensitivities of each sublayer and maps the resulting derivatives to the nodes. Full AD differentiates group velocity with respect to the node parameters. We also transform the node derivatives to the physical parameter basis $\rho$, $\alpha_H$, $\alpha_V$, $\beta_H$, $\beta_V$, and $\eta$.

For Rayleigh and Love waves at 0.05 and 0.10\,Hz, we normalize each comparison in the density--stiffness basis by dividing the largest absolute difference by the largest absolute entry of the reference array. Across the four cases, the projected node kernels differ from direct frequency AD by at most $3.9\times10^{-14}$, and direct frequency AD differs from Full AD by at most $1.2\times10^{-11}$. An independent centered finite-difference check of the group-velocity sensitivity at the surface node used $\beta_V$ for Rayleigh waves and $\beta_H$ for Love waves. The discrepancy was at most $4.6\times10^{-9}$ after normalization by the largest absolute Full AD sensitivity to the same parameter across all nodes.

Under refinement from level 7 to level 8, the normalized difference between the extrapolated projected node kernels ranged from $2.18\times10^{-14}$ to $1.51\times10^{-13}$ across the four cases, using level 8 as the reference. For the unextrapolated piecewise-constant kernel profiles, the largest difference at common interior depths was 0.29\% of the peak magnitude of the corresponding level-8 component.

\subsection{Hessian calculation}\label{subsec:hessian}
Differentiating the phase-velocity sensitivities with respect to the
model parameters instead of frequency yields the phase-velocity
Hessian. At fixed angular frequency, we differentiate the first-order
relation $\Delta_c\,\partial_i c+\Delta_i=0$ along the mode branch:
\begin{equation}
 \frac{\mathrm{d}}{\mathrm{d}p_j}
 \left(\Delta_c\,\partial_i c+\Delta_i\right)=0.
\end{equation}
For a simple root with $\Delta_c\ne0$, the Hessian entries are
\begin{equation}
 \partial_{ij}c\equiv
 \left.\frac{\partial^2 c}{\partial p_i\,\partial p_j}\right|_{\omega}
 = -\frac{\Delta_{ij}+\Delta_{ic}\,\partial_j c+\Delta_{jc}\,\partial_i c+\Delta_{cc}\,\partial_i c\,\partial_j c}{\Delta_c}.
\end{equation}
For layer-cake models, we use a second-order forward-mode AD implementation of this formula as an independent reference. For grid models, we check the Hessians against centered finite differences of the gradients (Section~\ref{sec:plan-l}). The second-order AD calculation propagates a full parameter Hessian through the scalar operations, which becomes costly as the number of model parameters grows.

For the surrogate calculations below, we instead obtain the first-order parameter sensitivities from the variational kernels and differentiate this calculation with first-order AD. This avoids nested AD and the propagation of a full parameter Hessian through each scalar operation. Here, the variational kernels are Fr\'echet sensitivity kernels for the continuous model, whereas $\partial_i c$ denotes the partial derivative of phase velocity with respect to the model parameter $p_i$. Let $\mathcal{G}_i(\bm{p},c)$ denote the variational expression for the phase-velocity derivative with respect to $p_i$, including the
eigenfunction calculation and the kernel integration and projection onto that parameter. Along this branch,
\begin{align}
 \partial_i c&=\mathcal{G}_i\bigl(\bm{p},c(\bm{p})\bigr),\\
 \partial_{ij}c
 &=\frac{\partial\mathcal{G}_i}{\partial p_j}
   +\frac{\partial\mathcal{G}_i}{\partial c}\,\partial_j c.
 \label{eq:variational-hessian-total-derivative}
\end{align}
The partial derivatives on the right-hand side treat $\bm{p}$ and $c$ as independent arguments.

In the first-order AD pass for $p_j$, we assign derivative one to $p_j$, zero to the other model parameters, and $\partial_j c$ to the phase velocity. Differentiating the complete variational calculation for all $i$---through the eigenfunctions, normalization, and energy integrals---produces column $j$ of the Hessian. Although stationarity removes the explicit eigenfunction variation from the first-order variational formula, the eigenfunctions must vary when that formula is differentiated to obtain the Hessian.

For a grid model, these derivatives are evaluated at the root of each layer approximation and extrapolated under the assumptions in Section~\ref{sec:romberg}. When only a $P$-dimensional reduced parameter subspace is needed ($P\ll M$, where $M$ is the total number of model parameters), seeding directional derivatives along the $P$ basis directions computes the projected Hessian in $P$ forward-mode AD passes per frequency rather than $M$. The outputs for each selected mode and frequency are the reference phase velocity, its gradient, and its Hessian in the specified parameter basis.

For all-solid grid models with stiffness interpolation, \texttt{Disper26} also computes phase-velocity Hessian rows for interface depths, including mixed derivatives with nodal material parameters and second derivatives with respect to interface depths. These derivatives use the depth coordinate of the input model, either flattened or spherical.

Both the second-order AD reference and the variational calculation require regular evaluation of the layer matrices and, for the variational approach, of the eigenfunction integrals when a vertical wavenumber vanishes (e.g., as phase velocity approaches a layer shear-wave speed). Following the regular representation introduced in Section~\ref{sec:matrix-framework} and detailed in Supplementary Section~S4, we express even combinations such as $\sinh(\nu h)/\nu$ as functions of $\nu^2$ instead of $\nu$, which avoids differentiating a square root at zero and yields finite first and second derivatives for both real and imaginary $\nu$. This removes the apparent singularity in the layer representation; the assumption of a simple secular root, $\Delta_c\ne0$, remains necessary for the Hessian formula above. Section~\ref{sec:plan-l} uses the shear-velocity gradient and Hessian to predict phase velocities for models with fixed interfaces.

\section{Predicting dispersion for larger shear-velocity perturbations}\label{sec:plan-l}

We seek a computationally inexpensive surrogate that predicts phase velocities accurately over a wider range of shear-velocity perturbations than a first-order approximation. We therefore include the phase-velocity Hessian in a second-order Taylor expansion about a single reference model.

\citet[Appendix~A]{YoshizawaKennett2002} selected a reference model for each path in their multimode waveform inversion, aiming to keep the required perturbations within $\pm2\%$, a range in which they expected first-order perturbation theory to work well. Here we hold the reference model fixed and compare first- and second-order Taylor approximations with direct phase-velocity calculations for the fundamental mode and first overtone of both Rayleigh and Love waves. 
All four curves meet the accuracy targets at every tested amplitude up to 2\% with the first-order approximation and up to 6\% with the second-order approximation.

\subsection{Reference model and Taylor approximation}
We calculate long-period dispersion for a PREM model without an ocean or sediments, using a homogeneous half-space below a physical depth of 2371\,km. We apply the Earth-flattening transformation of Section~\ref{subsec:eft}, with $p=0$ for Rayleigh waves and $p=3$ for Love waves. Thus, $v_f=(R_E/r)v_s$ for both wave types, while $\rho_f=(r/R_E)^2\rho_s$ for Rayleigh waves and $\rho_f=(r/R_E)^5\rho_s$ for Love waves. For each wave type, both Taylor approximations use the same flattened reference structure. We apply the corresponding transformation in the direct calculations and neglect gravity throughout this example.

We specify independent perturbations in $\ln\beta_V$ and $\ln\beta_H$ at nine depths in the flattened model (0, 5, 10, 15, 20, 30, 40, 50, and 60\,km), giving 18 model parameters. We interpolate these perturbations linearly in depth to the grid points used to calculate the dispersion curves. The Moho depth is fixed. For each velocity component, we apply the same logarithmic perturbation to the reference values on either side of the Moho. From 60 to 70\,km, the perturbations taper linearly to zero; grid points at or below 70\,km keep their reference values, and the forward model interpolates linearly between grid points within each material interval. At each grid point, the density and P-wave speed perturbations follow the scaling relations $\delta\ln\rho=0.4m_\beta$ and $\delta\ln \alpha_V=\delta\ln \alpha_H=0.6m_\beta$, where $m_\beta=(\delta\ln\beta_V+\delta\ln\beta_H)/2$. We keep $\eta$ fixed. The example covers the fundamental mode and first overtone of both wave types at ten frequencies from 0.0075 to 0.0300\,Hz, spaced by 0.0025\,Hz.

Let $\bm{m}$ denote the logarithmic shear-velocity parameters and $\bm{m}_0$ their reference values, with $\Delta\bm{m}=\bm{m}-\bm{m}_0$. For each mode and frequency, let $c_0$ be the reference phase velocity; we expand the normalized phase velocity $\phi(c)=c/c_0$ for Rayleigh waves and the normalized squared phase slowness $\phi(c)=(c_0/c)^2$ for Love waves. In preliminary tests, expanding $(c_0/c)^2$ gave smaller errors in the predicted Love-wave phase velocities than expanding $c/c_0$ directly. Both quantities are dimensionless and equal to one at the reference model. The second-order Taylor approximation about $\bm m_0$ is
\begin{equation}
  \widehat{\phi}_2(\Delta\bm m)
  = 1+\bm g_{\phi}^{T}\Delta\bm m
  +\frac12\Delta\bm m^{T}\bm H_{\phi}\Delta\bm m,
  \label{eq:surrogate-taylor-expansion}
\end{equation}
where $\bm g_{\phi}$ and $\bm H_{\phi}$ are the gradient and Hessian of $\phi(c)$ with respect to $\bm m$, evaluated at $\bm m_0$. We use the chain rule to express the phase-velocity derivatives from Section~\ref{subsec:hessian} in terms of the logarithmic model parameters and to differentiate $\phi(c)$, holding $c_0$ fixed. For Rayleigh waves, the gradient and Hessian of $c/c_0$ are those of $c$ divided by $c_0$.

We checked the columns of the phase-velocity Hessian for $\beta_V$ and $\beta_H$ at a flattened depth of 20\,km using centered finite differences of independently calculated gradients. We obtained these gradients by differentiating the propagator calculation of the secular function with AD (Section~\ref{subsec:hessian}). The check covered both modes of each wave type at 0.0075, 0.0200, and 0.0300\,Hz, with log-parameter steps of $2\times10^{-4}$ and $10^{-4}$. At the smaller step, the largest difference relative to the column norm was $1.635\times10^{-8}$ for Love waves and $2.040\times10^{-7}$ for Rayleigh waves.

The validation models use perturbations in $\ln\beta_V$ and $\ln\beta_H$ at the same nine depths. To generate directions with correlations between depths and between shear-velocity components, we used the covariance matrix
\begin{equation}
 \begin{aligned}
 \Sigma_{(a,i),(b,j)}
 &=s^2 R_{ab}
   \exp\!\left[-\frac{(x_i-x_j)^2}{2\ell^2}\right]+\epsilon\,\delta_{ab}\delta_{ij},\\
 x_i&=\ln\!\left(1+\frac{d_i}{30\,\mathrm{km}}\right),
 \end{aligned}
 \label{eq:surrogate-prior-covariance}
\end{equation}
where $a$ and $b$ denote the components ($V$ or $H$), $d_i$ are the nine depths at which we specify the perturbations, $s=0.035$ is the standard deviation, $\ell=0.4$, $R_{VV}=R_{HH}=1$, and $R_{VH}=R_{HV}=0.9$. The diagonal term $\epsilon=10^{-10}$ regularizes the Cholesky factorization.

Let $\bm{\Sigma}=\bm L\bm L^T$. In an earlier validation of the surrogate, we generated 32 perturbation directions by normalizing independent 18-dimensional standard Gaussian vectors and applying $\bm L$. Each direction was used with both signs, and each signed perturbation was rescaled to the target maximum relative shear-velocity anomaly. This procedure yields 64 models at each of six perturbation amplitudes (0.5, 1, 2, 4, 6, and 8\%) and a further 64 models at 10\% for a separate stress test. Here we retained those directions, the wave-specific choices of $\phi(c)$, and the original numerical error thresholds. We recalculated each perturbed model's dispersion curves with the direct solver and the wave-dependent Earth-flattening transformation. We denote these numerical reference velocities by $c_{\mathrm{exact}}$.

\subsection{Range of perturbations at fixed accuracy}

In this section, we measure the perturbation amplitude $\delta_{\max}$ by the largest absolute relative change in either $\beta_V$ or $\beta_H$ on the forward grid. For each amplitude, we compare both approximations with the direct solutions for the same 64 models, using the absolute relative phase-velocity error $|\widehat c-c_{\mathrm{exact}}|/c_{\mathrm{exact}}$. For each dispersion curve and frequency, we require the 90th percentile (p90) of these errors to be at most $0.1\%/3$ and the 99th percentile (p99) to be at most 0.1\%. We also calculate the root-mean-square (RMS) error across the ten frequencies for each model and require its p90 over the 64 models to be at most $0.1\%/3$ for each curve. The 0.1\% error scale specifies the desired accuracy relative to the direct calculation (comparable to the $\sim 0.07\%$ solid background-gravity correction in Section~\ref{subsec:gravity-effects}, which would be applied separately to the reference model).

All four curves meet these targets at every tested amplitude through 2\% with the first-order approximation and through 6\% when the Hessian is included (Table~\ref{tab:surrogate-range}). At the next sampled amplitude for each approximation, the p90 error of the fundamental Love mode exceeds the target at some frequencies.

\begin{table*}[t]
    \seismicatablestyle
    \begin{tabular}{lccc}
        Taylor order & \shortstack{Largest $\delta_{\max}$ meeting\\all targets} & \shortstack{Next tested\\$\delta_{\max}$} & \shortstack{Largest p90 error\\at the next $\delta_{\max}$} \\
        \hline
        First  & 2\% & 4\% & 0.124\% \\
        Second & 6\% & 8\% & 0.0543\% \\
    \end{tabular}
    \caption{Range of shear-velocity perturbations meeting the phase-velocity accuracy targets for all four dispersion curves. Each amplitude $\delta_{\max}$ is assessed separately. The last column reports the maximum across curves and frequencies of the p90 error over 64 models. The corresponding target is $0.1\%/3$.}
    \label{tab:surrogate-range}
\end{table*}

\begin{figure}[!htbp]
\centering
\includegraphics[width=\linewidth]{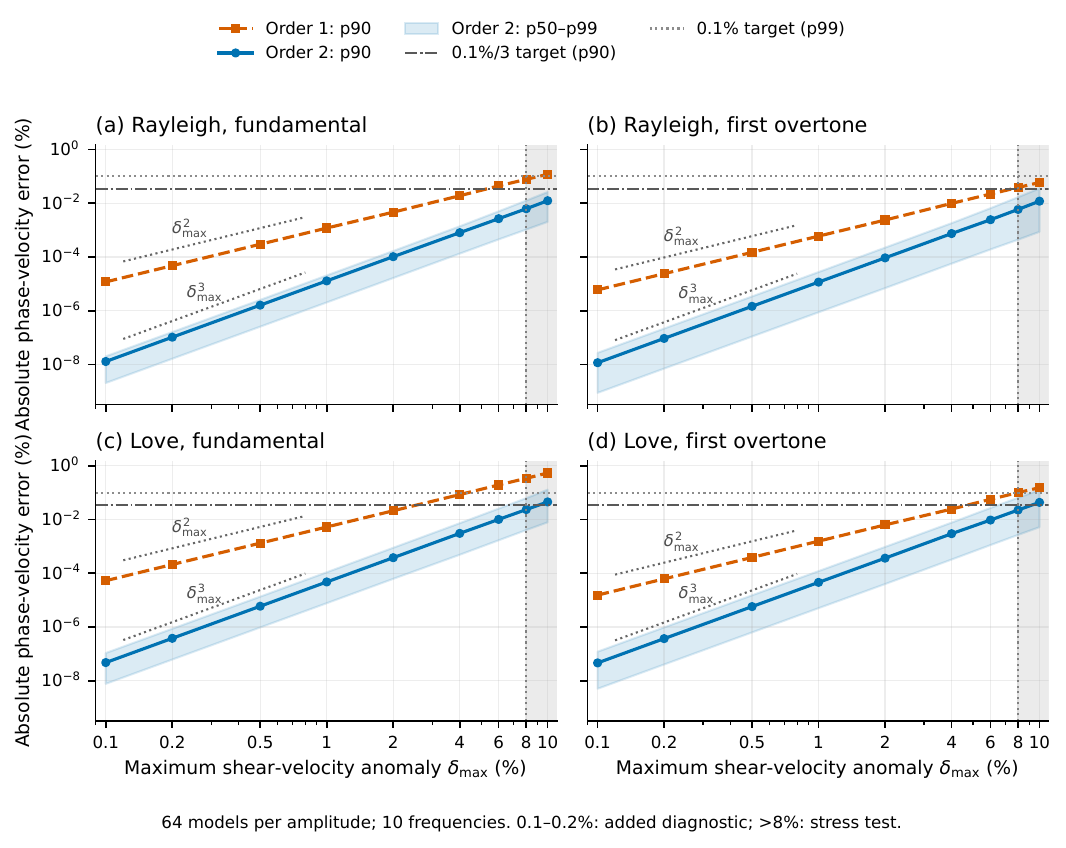}
\caption{Phase-velocity errors of the first- and second-order Taylor predictions as a function of shear-velocity perturbation amplitude $\delta_{\max}$. The panels show Rayleigh waves in (a) the fundamental mode and (b) the first overtone, and Love waves in (c) the fundamental mode and (d) the first overtone. Lines indicate p90 errors. The blue band spans the 50th to 99th percentiles for the second-order prediction. Each amplitude pools 64 models and ten frequencies. The added 0.1 and 0.2\% points use the same perturbation directions as the primary validation and serve as a convergence diagnostic. Dotted guides indicate $\delta_{\max}^2$ and $\delta_{\max}^3$ scaling, and horizontal lines mark the $0.1\%/3$ (p90) and $0.1\%$ (p99) targets. Errors are $100|\widehat c-c_{\mathrm{exact}}|/c_{\mathrm{exact}}$.  For both Taylor orders, we expand $c/c_0$ for Rayleigh waves and $(c_0/c)^2$ for Love waves and convert the predictions back to phase velocity. Shading beyond 8\% marks the separate 10\% stress test.}\label{fig:plan-l-amplitude}
\end{figure}

Figure~\ref{fig:plan-l-amplitude} shows how the errors grow with $\delta_{\max}$, pooling models and frequencies at each amplitude. Additional runs at 0.1 and 0.2\% used the same perturbation directions to test small-amplitude scaling. Over 0.1--0.5\%, the p90 error grows approximately as $\delta_{\max}^2$ for the first-order approximation and as $\delta_{\max}^3$ for the second-order approximation. Tightening the direct-solver tolerances has a negligible effect on these errors. At 8\%, the pooled second-order p99 errors are 0.0126\% and 0.0168\% for the Rayleigh fundamental mode and first overtone, and 0.0617\% and 0.0640\% for the corresponding Love modes. In the 10\% stress test, the Love-wave values rise to 0.128\% and 0.124\%, while the Rayleigh-wave values remain below 0.04\% (0.026\% and 0.036\%).

We also assessed the full set of 384 models by pooling the six amplitudes from 0.5 to 8\% at each frequency. For the second-order approximation, the largest frequency-specific p90 and p99 errors in this set are 0.014\% and 0.063\%, and the largest p90 of the RMS errors is 0.010\%. All three meet their targets. As additional diagnostics over 1--6\%, we checked that the second-order residual slope is at least 2.7 and that the second-order p90 errors are at most half the first-order values. The measured slopes are 2.94--3.10, and the second-order p90 errors are at most 0.30 times the first-order values.

\begin{figure}[!htbp]
\centering
\includegraphics[width=\linewidth]{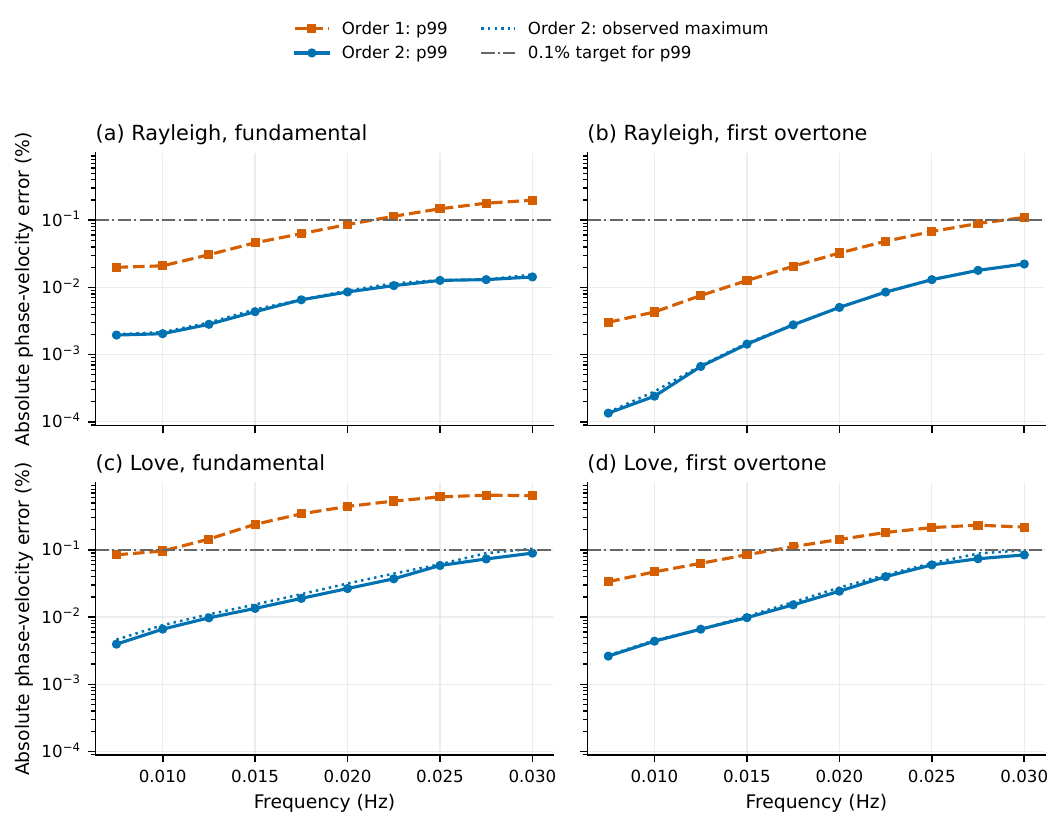}
\caption{Frequency dependence of phase-velocity error for the 64 models at $\delta_{\max}=8\%$ for (a) fundamental Rayleigh, (b) first-overtone Rayleigh, (c) fundamental Love, and (d) first-overtone Love waves.
At each sampled frequency, the dashed and solid curves show the p99 errors of the first- and second-order approximations, respectively. The dotted blue curve traces the largest second-order error among the 64 models. The horizontal line marks the 0.1\% target for p99.}\label{fig:plan-l-frequency}
\end{figure}

Pooling the amplitudes brings the p90 below its target even though it exceeds the target for the 8\% models alone (Table~\ref{tab:surrogate-range}). Figure~\ref{fig:plan-l-frequency} shows the upper tail of the error distribution at each frequency for the 8\% models. Errors peak toward the higher frequencies (0.025--0.030\,Hz) where fundamental-mode sensitivity concentrates within the perturbed 0--60\,km layer, whereas at the lowest frequencies (0.0075--0.010\,Hz) much of the mode energy samples the unperturbed deeper mantle below 70\,km. The maximum second-order errors for the fundamental mode and first overtone are 0.0156\% and 0.0226\% for Rayleigh waves, and 0.104\% and 0.0992\% for Love waves.

All 3840 model--frequency pairs in the primary validation set contributed to the error estimates for each curve. We confirmed root order and mode identity using eigenfunction assignments, eigenfunction or kernel overlaps, and group-velocity continuity. 

These results cover the sampled amplitudes along 32 perturbation directions, each used with both signs. The tests span periods of 33--133\,s and use fixed interfaces, with shear-velocity perturbations specified at 0--60\,km and coupled changes in density and P-wave speeds. In an inversion, the usefulness of a single reference model would depend on how closely the structures explored match this family, particularly if interface depths, deeper mantle structure, shorter periods, density, or P-wave speeds vary independently.

\subsection{Cost of repeated dispersion calculations}
\begin{figure}[!htbp]
\centering
\includegraphics[width=\linewidth]{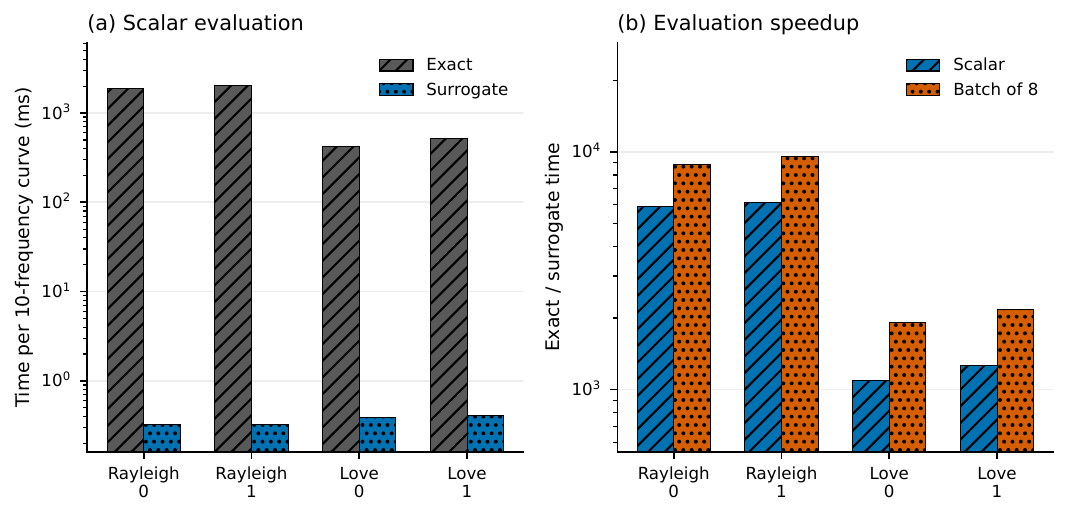}
\caption{Evaluation cost of the second-order Taylor surrogate. (a) Scalar time per ten-frequency dispersion curve. (b) Exact-to-surrogate time ratios for scalar queries and batches of eight. Mode numbers 0 and 1 denote the fundamental mode and first overtone. Times are the minima of five repetitions and exclude the initial reference calculations and the collection of validation data.}\label{fig:plan-l-runtime}
\end{figure}

Within the tested range of perturbations, the same Taylor coefficients can be used for each new shear-velocity profile. Computing the coefficients from scratch for all four ten-frequency curves, including mode identification in the two flattened reference models, took 92.75\,s on eight processes. For timing, we selected eight perturbed models from a development set separate from the models used to assess accuracy. After coefficient construction, predicting one ten-frequency curve for the first of these models took 321.43--408.89\,$\mu$s, compared with 426.47--2011.34\,ms for the direct calculation (Figure~\ref{fig:plan-l-runtime}a).
At the measured times for evaluating all four curves one model at a time, about 20 models suffice to recover the initial cost (or about 150 models when the direct calculations are also distributed across eight processes).

The direct solver used a relative tolerance of $10^{-9}$, up to six refinement steps, and checks on the phase-velocity roots and mode branches. The timed calculations used adaptive stopping. For validation, we also required a minimum refinement level of five. With these settings, the speedups for this single model were 5871 and 6135 for the Rayleigh fundamental mode and first overtone, and 1093 and 1262 for the corresponding Love modes. For the full batch of eight, the speedups ranged from 1922 to 9543 (Figure~\ref{fig:plan-l-runtime}b). Even when the direct solver is run at a looser relative tolerance of $10^{-5}$ (subdivision level~1) using unchecked continuation, evaluating all four curves takes about 0.24\,s per model on one worker (1.5\,s with all-point mode verification), so the surrogate evaluation (1.45\,ms for all four curves) remains two to three orders of magnitude faster. These forward-evaluation times apply to the benchmark hardware and exclude the cost of generating the validation set.

\FloatBarrier
\section{Conclusions}
\texttt{Disper26} combines analytical Haskell/minor-matrix propagation with Richardson extrapolation to calculate Love- and Rayleigh-wave dispersion in VTI models with smooth gradients and discontinuities. Numerical tests show that Richardson extrapolation accelerates the convergence of phase velocity as the layers are refined. With matched compiler optimization, \texttt{Disper26} ran faster than \texttt{DISPER80} on the shared 56-layer isotropic model under all three \texttt{Disper26} mode-verification policies. The same ordering held for the continuous VTI profiles at each of the three absolute phase-velocity error targets.

For a PREM-like model with a 3-km ocean, background gravity in the water column changes Rayleigh-wave phase velocity by about $-0.3\%$ near 7\,s, while the solid contribution reaches about $-0.07\%$ near 30--40\,s. We compare the flat-Earth phase velocities with \texttt{Mineos} calculations for the corresponding spherical model under the Cowling approximation. Adding the first-order fluid and solid background-gravity corrections to the nongravitating flat-Earth solution reduces the maximum absolute difference to 0.899\,m/s (about 0.023\%) over 22 sampled periods spanning approximately 1--100\,s.

We implement Woodhouse's mode count using signed zero crossings, with boundary and sign conventions for a layered half-space. The count helps identify the phase-velocity mode numbers for isolated trapped-mode branches. Along a smooth mode branch with a simple root of the secular equation, automatic differentiation of variational phase-velocity kernels yields group-velocity sensitivities and phase-velocity Hessians. 
In the eight-node model, the group-velocity node sensitivities agree with independent AD calculations at 0.05 and 0.10\,Hz. For the grid model used to construct the surrogate, the phase-velocity Hessian columns for $\beta_V$ and $\beta_H$ at a flattened depth of 20\,km agree with centered finite differences of independently computed gradients at three frequencies.

The Hessians enable local second-order Taylor surrogates. In an 18-parameter example for shallow shear-velocity perturbations with fixed interfaces, 90th-percentile relative phase-velocity errors of the second-order surrogate scale approximately cubically with anomaly amplitude $\delta_{\max}$ over 0.1--0.5\%. At $\delta_{\max}=8\%$, the 99th-percentile relative prediction errors, pooled over models and frequencies, are below 0.07\% for the fundamental mode and first overtone of both wave types. After reference construction, the speedup over direct calculation ranged from 1093 to 6135 across the four ten-frequency curves timed for one model from the development set under the benchmark solver settings. The computational cost and posterior accuracy of inversions using the surrogate remain to be evaluated.

\section*{Acknowledgements}
K.N. was supported by JSPS KAKENHI (Grant Number 24K07170).
The author used ChatGPT (through the ChatGPT for Academic Researchers program) and Claude (through the Claude Team plan for scientists) for English-language editing and manuscript consistency checks. Fable 5.2 and Gemini Carbon provided feedback on manuscript revisions and submission formatting. The author reviewed the edits and takes full responsibility for the manuscript and software.

\section*{Author contributions}
Kiwamu Nishida was responsible for conceptualization, methodology, software, validation, formal analysis, drafting, review and editing, visualization, and funding acquisition.

\section*{Data and code availability}
  The anisotropic PREM table (\path{PREM_ANISOTROPIC_IDV.csv}) is distributed through the EarthScope Earth Model Collaboration \citep{IRISPREM,Trabant2012}. The copy distributed with \texttt{Disper26} as \path{disper26/data/model_PREM_aniso.csv} preserves all 97 numerical rows. The model descriptions in Sections~\ref{subsec:eft}, \ref{sec:prem-cmp}, and \ref{sec:plan-l} specify the flattening and depth ranges used in the individual comparisons. The bundled PREM tables and adapted model inputs are distributed under the Creative Commons Attribution 4.0 International license.

  \texttt{Disper26} is implemented in C++17 using \texttt{Eigen} and \texttt{autodiff}, with C, Fortran, and Python interfaces. The source code is available at \url{https://github.com/qnishida/Disper26} under the GNU General Public License, version~2 or later, and Version~0.1.106 is archived on Zenodo \citep[][\doi{10.5281/zenodo.24774016}]{Disper26-software}. The archive contains model inputs, saved numerical results, source snapshots, and verification and plotting scripts for selected \texttt{Disper26} calculations. The comparisons in Sections~\ref{subsec:gravity-effects} and~\ref{sec:prem-cmp} use separately distributed \texttt{Mineos} and \texttt{DISPER80} executables, respectively. The outputs used for those comparisons are maintained separately in the research archive.
  
\section*{Competing interests}
The author declares no competing interests.

\bibliography{ref}

@article{Aki1963-zw,
  author  = {Aki, Keiiti and Kaminuma, Katsutada},
  title   = {Phase Velocity of {Love} Waves in {Japan} (Part 1):
             {Love} Waves from the {Aleutian} Shock of March 9, 1957},
  journal = {Bulletin of the Earthquake Research Institute},
  year    = {1963},
  volume  = {41},
  pages   = {243--259},
  doi     = {10.15083/0000033741}
}

@article{AndersonRegan1983,
  author  = {Anderson, Don L. and Regan, J.},
  title   = {Uppermantle anisotropy and the oceanic lithosphere},
  journal = {Geophysical Research Letters},
  year    = {1983},
  volume  = {10},
  number  = {9},
  pages   = {841--844},
  doi     = {10.1029/GL010i009p00841}
}

@ARTICLE{Tanimoto2005-jr,
  title     = "Prograde Rayleigh wave particle motion",
  author    = "Tanimoto, T and Rivera, L",
  journal   = "Geophysical Journal International",
  publisher = "Oxford Academic",
  volume    =  162,
  number    =  2,
  pages     = "399--405",
  month     =  aug,
  year      =  2005,
  doi       = "10.1111/j.1365-246X.2005.02481.x",
  issn      = "0956-540X"
}

@ARTICLE{Cercato2007-nd,
  title     = "Computation of partial derivatives of Rayleigh-wave phase
               velocity using second-order subdeterminants",
  author    = "Cercato, M",
  journal   = "Geophysical Journal International",
  publisher = "Oxford University Press (OUP)",
  volume    =  170,
  number    =  1,
  pages     = "217--238",
  month     =  jul,
  year      =  2007,
  doi       = "10.1111/j.1365-246x.2007.03383.x",
  issn      = "0956-540X,1365-246X",
  language  = "en"
}

@ARTICLE{Urban1993-xq,
  title     = "Computation of analytical partial derivatives of phase and group
               velocities for Rayleigh waves with respect to structural
               parameters",
  author    = "Urban, Ludvík and Cichowicz, Artur and Vaccari, Franco",
  journal   = "Studia Geophysica et Geodaetica",
  publisher = "Springer Science and Business Media LLC",
  volume    =  37,
  number    =  1,
  pages     = "14--36",
  month     =  mar,
  year      =  1993,
  doi       = "10.1007/bf01613919",
  issn      = "0039-3169,1573-1626",
  language  = "en"
}

@ARTICLE{Liu2024-on,
  title     = "Multimodal surface wave inversion with automatic differentiation",
  author    = "Liu, Feng and Li, Junlun and Fu, Lei and Lu, Laiyu",
  journal   = "Geophysical Journal International",
  publisher = "Oxford University Press (OUP)",
  volume    =  238,
  number    =  1,
  pages     = "290--312",
  month     =  may,
  year      =  2024,
  doi       = "10.1093/gji/ggae155",
  issn      = "1365-246X,0956-540X",
  language  = "en"
}

@article{Saito2006,
  author  = {Saito, Masanori},
  title   = {Fast calculation of the Jacobian of surface wave phase velocity},
  journal = {BUTSURI-TANSA (Geophysical Exploration)},
  volume  = {59},
  number  = {4},
  pages   = {381--388},
  year    = {2006},
  doi     = {10.3124/segj.59.381},
  note    = {(in Japanese)}
}

@article{Saito1978,
  author  = {Saito, Masanori},
  title   = {Approximations of {$\sinh x/x$} in Haskell's Matrix Method},
  journal = {Zisin (Journal of the Seismological Society of Japan)},
  volume  = {31},
  number  = {2},
  pages   = {233--234},
  year    = {1978},
  doi     = {10.4294/zisin1948.31.2_233},
  note    = {(in Japanese)}
}

@ARTICLE{Bhattacharya2025-rm,
  title     = "Dispersion equations of surface-waves in a spherical layered
               Earth through exact Earth flattening transformation and
               propagator matrix",
  author    = "Bhattacharya, S N",
  journal   = "Pure and Applied Geophysics",
  publisher = "Springer Science and Business Media LLC",
  volume    =  182,
  number    =  2,
  pages     = "527--536",
  month     =  feb,
  year      =  2025,
  doi       = "10.1007/s00024-025-03659-5",
  issn      = "0033-4553,1420-9136",
  language  = "en"
}

@ARTICLE{Pan2025-lz,
  title     = "Efficient computation of dispersion curves in
               low-velocity-layered half-spaces",
  author    = "Pan, Lei and Chen, Xiaofei",
  journal   = "Bulletin of the Seismological Society of America",
  publisher = "Seismological Society of America (SSA)",
  volume    =  115,
  number    =  4,
  pages     = "1381--1391",
  month     =  aug,
  year      =  2025,
  doi       = "10.1785/0120250003",
  issn      = "0037-1106,1943-3573",
  language  = "en"
}

@ARTICLE{Yuan2024-hw,
  title     = "Computation and analysis of surface wave dispersion and
               attenuation in layered viscoelastic-vertical transversely
               isotropic media by the generalized {R}/{T} coefficient method",
  author    = "Yuan, Shichuan and Pan, Lei and Shi, Caiwang and Song, Xianhai
               and Chen, Xiaofei",
  journal   = "Geophysical Journal International",
  publisher = "Oxford University Press (OUP)",
  volume    =  238,
  number    =  3,
  pages     = "1505--1529",
  month     =  jul,
  year      =  2024,
  doi       = "10.1093/gji/ggae207",
  issn      = "0956-540X,1365-246X",
  language  = "en"
}

@ARTICLE{Chen1993-sz,
  title     = "A systematic and efficient method of computing normal modes for
               multilayered half-space",
  author    = "Chen, Xiaofei",
  journal   = "Geophysical Journal International",
  publisher = "Oxford University Press (OUP)",
  volume    =  115,
  number    =  2,
  pages     = "391--409",
  month     =  nov,
  year      =  1993,
  doi       = "10.1111/j.1365-246x.1993.tb01194.x",
  issn      = "0956-540X,1365-246X",
  language  = "en"
}

@ARTICLE{Anderson1961-px,
  title   = "Elastic wave propagation in layered anisotropic media",
  author  = "Anderson, D L",
  journal = "Journal of Geophysical Research",
  volume  =  66,
  number  =  9,
  pages   = "2953--2963",
  year    =  1961,
  doi       = "10.1029/JZ066i009p02953",
  issn    = "0148-0227"
}

@ARTICLE{Biswas1970-ae,
  title     = "Exact earth-flattening calculation for Love waves",
  author    = "Biswas, N N and Knopoff, L",
  journal   = "Bulletin of the Seismological Society of America",
  volume    =  60,
  number    =  4,
  pages     = "1123--1137",
  doi       = "10.1785/BSSA0600041123",
  year      =  1970,
  issn      = "0037-1106",
  language  = "en"
}

@ARTICLE{Biswas1972-pr,
  title     = "Earth-flattening procedure for the propagation of Rayleigh wave",
  author    = "Biswas, N N",
  journal   = "Pure and Applied Geophysics",
  publisher = "Springer Science and Business Media LLC",
  volume    =  96,
  number    =  1,
  pages     = "61--74",
  month     =  dec,
  year      =  1972,
  doi       = "10.1007/bf00875629",
  issn      = "0033-4553,1420-9136",
  language  = "en"
}

@ARTICLE{Bhattacharya1997-fw,
  title     = "A flattening transformation for {P-SV} waves in a
               transversely isotropic Earth",
  author    = "Bhattacharya, S N and Arora, Swarn",
  journal   = "Bulletin of the Seismological Society of America",
  publisher = "Seismological Society of America (SSA)",
  volume    =  87,
  number    =  5,
  pages     = "1297--1304",
  month     =  oct,
  year      =  1997,
  doi       = "10.1785/bssa0870051297",
  issn      = "0037-1106,1943-3573",
  language  = "en"
}

@ARTICLE{Ikeda2013-hc,
  title   = "Computation of Rayleigh Waves on Transversely Isotropic Media by
             the Reduced Delta Matrix Method",
  author  = "Ikeda, T and Matsuoka, T",
  journal = "Bulletin of the Seismological Society of America",
  volume  =  103,
  number  =  3,
  pages   = "2083--2093",
  month   =  jun,
  year    =  2013,
  doi     = "10.1785/0120120207",
  issn    = "0037-1106"
}

@INCOLLECTION{Takeuchi1972-hk,
  title     = "Seismic Surface Waves",
  author    = "Takeuchi, H and Saito, M",
  editor    = "Bolt, B A",
  booktitle = "Seismology: Surface Waves and Earth Oscillations",
  series    = "Methods in Computational Physics: Advances in Research and Applications",
  publisher = "Academic Press",
  address   = "New York",
  doi       = "10.1016/B978-0-12-460811-5.50010-6",
  volume    =  11,
  pages     = "217--295",
  year      =  1972
}

@INCOLLECTION{Saito1988-po,
  title     = "{DISPER80}: a subroutine package for calculation of seismic
               normal-mode solutions",
  author    = "Saito, Masanori",
  editor    = "Doornbos, D J",
  booktitle = "Seismological Algorithms: Computational Methods and Computer
               Programs",
  publisher = "Academic Press",
  address   = "London",
  pages     = "293--319",
  year      =  1988
}

@ARTICLE{Dunkin1965-xl,
  title     = "Computation of modal solutions in layered, elastic media at high
               frequencies",
  author    = "Dunkin, John W",
  journal   = "Bulletin of the Seismological Society of America",
  publisher = "Seismological Society of America (SSA)",
  volume    =  55,
  number    =  2,
  pages     = "335--358",
  month     =  apr,
  year      =  1965,
  doi       = "10.1785/bssa0550020335",
  issn      = "0037-1106,1943-3573",
  language  = "en"
}

@ARTICLE{Komatitsch2002-global,
  title   = "Spectral-element simulations of global seismic wave propagation---{II}.
             Three-dimensional models, oceans, rotation and self-gravitation",
  author  = "Komatitsch, Dimitri and Tromp, Jeroen",
  journal = "Geophysical Journal International",
  volume  = "150",
  number  = "1",
  pages   = "303--318",
  year    = "2002",
  doi     = "10.1046/j.1365-246X.2002.01716.x"
}

@ARTICLE{vanDriel2021-sg,
  title   = "On the modelling of self-gravitation for full {3-D} global seismic wave propagation",
  author  = "van Driel, Martin and Kemper, Johannes and Boehm, Christian",
  journal = "Geophysical Journal International",
  volume  = "227",
  number  = "1",
  pages   = "632--643",
  year    = "2021",
  doi     = "10.1093/gji/ggab237"
}

@MISC{Mineos-software,
  title        = "{Mineos}: seismic normal-mode calculations",
  author       = "Masters, Guy and Woodhouse, John and Gilbert, Freeman",
  year         =  2011,
  howpublished = "Computational Infrastructure for Geodynamics",
  url          = "https://github.com/geodynamics/mineos",
  note         = "Source code, version 1.0.2"
}

@INCOLLECTION{Woodhouse2015-yq,
  title     = "Theory and Observations - Earth's Free Oscillations",
  author    = "Woodhouse, J H and Deuss, A",
  editor    = "Schubert, Gerald",
  booktitle = "Treatise on Geophysics: Deep Earth Seismology",
  volume    = 1,
  edition   = "Second",
  publisher = "Elsevier",
  pages     = "79--115",
  year      =  2015,
  doi       = "10.1016/b978-0-444-53802-4.00002-6",
  isbn      =  9780444538031
}

@INCOLLECTION{Woodhouse1988-oi,
  title     = "The calculation of the eigenfrequencies and eigenfunctions of the
               free oscillations of the earth and the sun",
  author    = "Woodhouse, J H",
  editor    = "Doornbos, D J",
  booktitle = "Seismological Algorithms: Computational Methods and Computer
               Programs",
  publisher = "Academic Press",
  address   = "London",
  pages     = "321--370",
  year      =  1988
}

@ARTICLE{Haskell1953-wc,
  title     = "The dispersion of surface waves on multilayered media",
  author    = "Haskell, N A",
  journal   = "Bulletin of the Seismological Society of America",
  publisher = "Seismological Society of America (SSA)",
  volume    =  43,
  number    =  1,
  pages     = "17--34",
  month     =  jan,
  year      =  1953,
  doi       = "10.1785/bssa0430010017",
  issn      = "0037-1106,1943-3573",
  language  = "en"
}

@ARTICLE{Giles2002-ok,
  title     = "Adjoint methods for {PDEs}: a posteriori error analysis and
               postprocessing by duality",
  author    = "Giles, Michael B and Süli, Endre",
  journal   = "Acta Numerica",
  publisher = "Cambridge University Press (CUP)",
  volume    =  11,
  pages     = "145--236",
  month     =  jan,
  year      =  2002,
  doi       = "10.1017/s096249290200003x",
  issn      = "1474-0508,0962-4929",
  language  = "en"
}

@ARTICLE{Gragg1965-lp,
  title     = "On extrapolation algorithms for ordinary initial value problems",
  author    = "Gragg, William B",
  journal   = "Journal of the Society for Industrial and Applied Mathematics, Series B: Numerical Analysis",
  publisher = "Society for Industrial \& Applied Mathematics (SIAM)",
  volume    =  2,
  number    =  3,
  pages     = "384--403",
  month     =  jan,
  year      =  1965,
  doi       = "10.1137/0702030",
  issn      = "0887-459X,2168-3581"
}

@BOOK{Dahlen1998-hr,
  title     = "Theoretical Global Seismology",
  author    = "Dahlen, F A and Tromp, J",
  publisher = "Princeton University Press",
  address   = "Princeton",
  isbn      = "9780691001241",
  doi       = "10.1515/9780691216157",
  year      =  1998
}

@ARTICLE{YoshizawaKennett2002,
  title   = "Non-linear waveform inversion for surface waves with a
             neighbourhood algorithm---application to multimode dispersion
             measurements",
  author  = "Yoshizawa, K. and Kennett, B. L. N.",
  journal = "Geophysical Journal International",
  year    = 2002,
  volume  = 149,
  number  = 1,
  pages   = "118--133",
  doi     = "10.1046/j.1365-246X.2002.01634.x"
}

@article{DziewonskiAnderson1981,
  author  = {Dziewonski, Adam M. and Anderson, Don L.},
  title   = {Preliminary reference {Earth} model},
  journal = {Physics of the Earth and Planetary Interiors},
  volume  = {25},
  number  = {4},
  pages   = {297--356},
  year    = {1981},
  doi     = {10.1016/0031-9201(81)90046-7}
}

@misc{IRISPREM,
  author       = {{Incorporated Research Institutions for Seismology}},
  title        = {Preliminary Reference Earth Model ({PREM})},
  howpublished = {Seismological Facility for the Advancement of Geoscience},
  year         = {2011},
  doi          = {10.17611/DP/9991844}
}

@article{Trabant2012,
  author  = {Trabant, C. and Hutko, A. R. and Bahavar, M. and Karstens, R. and Ahern, T. and Aster, R.},
  title   = {Data Products at the {IRIS DMC}: Stepping Stones for Research and Other Applications},
  journal = {Seismological Research Letters},
  volume  = {83},
  number  = {5},
  pages   = {846--854},
  year    = {2012},
  doi     = {10.1785/0220120032}
}

@misc{Disper26-software,
  author       = {Nishida, Kiwamu},
  title        = {{Disper26}: Version 0.1.106},
  howpublished = {Zenodo},
  year         = {2026},
  doi          = {10.5281/zenodo.24774016},
  type         = {software}
}
\end{document}